\documentclass[twocolumn,aps,superscriptaddress,longbibliography,amsmath,amssymb,reprint]{revtex4-2} 
\usepackage{bm}
\usepackage{amsmath}
\usepackage{amssymb}
\usepackage{times}
\usepackage[usenames,dvipsnames]{color}
\usepackage[table]{xcolor}
\usepackage{graphicx}
\usepackage{dcolumn}
\usepackage{simplewick}
\usepackage{hyperref}
\usepackage{mathrsfs}
\usepackage{romannum}
\usepackage{dcolumn}
\usepackage[utf8]{inputenc}
\usepackage[T1]{fontenc}
\usepackage{mathptmx}
\DeclareUnicodeCharacter{2010}{-}% support older LaTeX versions

\hypersetup{
  colorlinks=false,
  colorlinks=true,
  citecolor=blue,
  linkcolor=blue,
  urlcolor=blue}

\begin{document}
%\preprint{AIP/123-QED}
%\title{Fock-space relativistic coupled-cluster study of spectroscopic properties of $\rm Th^{3+}$ nuclear clock}
\title{Relativistic coupled-cluster study of $^{229}\mathrm{Th}^{3+}$ for precision optical clock, 
alpha variation, and electron-bridge coupling to nuclear transition}

\author{Palki Gakkhar}
\affiliation{Department of Physics, Indian Institute of Technology,
             Hauz Khas, New Delhi 110016, India}

%\author{Ravi Kumar}
%\affiliation{Department of Chemistry, University of Zurich,
%             Switzerland}             

\author{D. Angom}
\affiliation{Department of Physics, Manipur University,
             Canchipur 795003, Manipur, India}

\author{B. K. Mani}
\email{bkmani@physics.iitd.ac.in}
\affiliation{Department of Physics, Indian Institute of Technology,
             Hauz Khas, New Delhi 110016, India}

\begin{abstract}
We present a relativistic coupled-cluster study of $^{229}\mathrm{Th}^{3+}$ as a 
platform for optical and nuclear clock spectroscopy. By combining calculated atomic 
properties with precise experimental measurements, we determine the nuclear magnetic 
dipole and electric quadrupole moments and changes in the mean-square nuclear charge 
radius. For the $5f_{5/2}\rightarrow5f_{7/2}$ electronic clock transition, we evaluate 
the dominant systematic effects and find small differential second-order Zeeman and 
blackbody-radiation shifts. Among the transitions studied, $5f_{5/2}\rightarrow6d_{3/2}$ 
exhibits the largest sensitivity to variation of the fine-structure constant, with 
$K_{\alpha}=-8.5$. The coexistence of a low-energy nuclear transition in the same 
ion further enables frequency-ratio comparisons between electronic and nuclear clocks, 
providing a sensitive probe of possible variation of the fine-structure constant.
We further investigate electron-bridge coupling between electronic states and the 
low-energy nuclear transition. The calculated bridge rates depend strongly on both 
the intermediate electronic state and the nuclear transition energy. Accounting for 
this energy dependence, we identify the $7p_{1/2}\rightarrow7s_{1/2}$ and 
$7s_{1/2}\rightarrow7p_{1/2}$ transitions as favorable M1 and E2 electron-bridge pathways, 
respectively. Together, these results connect optical-clock spectroscopy, tests of 
fundamental-constant variation, and electron-bridge access to the nuclear transition 
within a common ionic system.
\end{abstract}

\maketitle
%%%%%%%%%%%%%%%%%%%%%%%%%%%%%%%%%%%%%%%%%%%%%%%%%%%%%%%%%%%%%%%%%%%%% 
%%%%%%%                 Section: Introduction                  %%%%%% 
%%%%%%%%%%%%%%%%%%%%%%%%%%%%%%%%%%%%%%%%%%%%%%%%%%%%%%%%%%%%%%%%%%%%%

\section{Introduction}

\begin{figure*}
\includegraphics[scale = 0.60, angle=0]{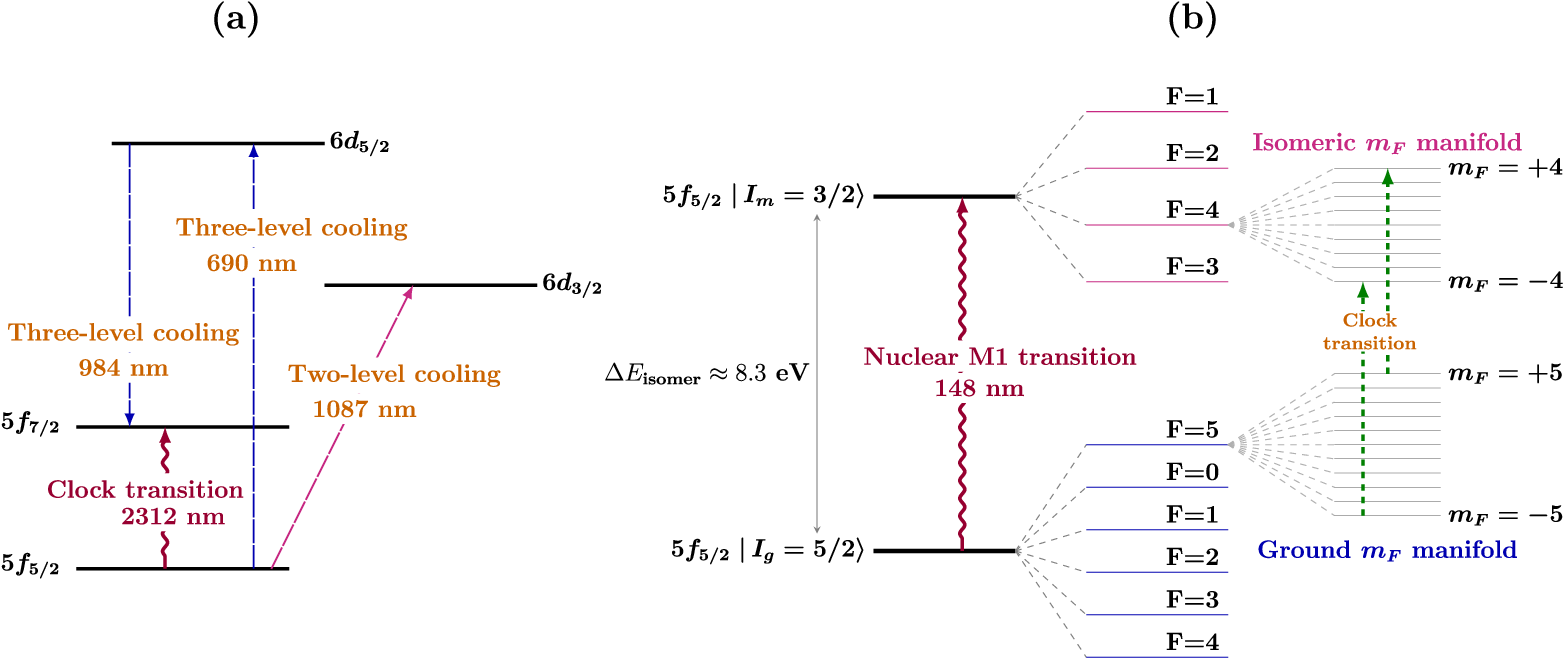}
\caption{A schematic layout of the $^{229}\text{Th}^{3+}$ trapped-ion configuration. 
(a) The electronic energy level scheme illustrating the proposed optical atomic clock 
transition ($5f_{5/2} \rightarrow 5f_{7/2}$) alongside the cooling transition lines (b) 
Schematic energy level diagram of the $^{229}\text{Th}^{3+}$ nuclear clock system. The 
atomic hyperfine structures of the $5f_{5/2}$ electronic ground state are plotted for 
both the nuclear ground state ($I_g = 5/2$) and the nuclear isomeric state ($I_m = 3/2$). 
The green dashed lines highlight the magnetic-field-insensitive, stretched-state clock 
transitions $\lvert F=5, m_F=\pm5 \rangle \rightarrow \lvert F=4, m_F=\pm4 \rangle$.}
\label{energy-levels-diag}
\end{figure*}

The low-lying isomeric state of $^{229} \rm{Th}$ makes its nuclear transition a 
unique candidate for a nuclear clock and for precision tests of fundamental 
physics \cite{kraemer-23, peik-21}. At the same time, $^{229}\mathrm{Th}^{3+}$ 
supports a long-lived electronic transition, $5f_{5/2}\rightarrow5f_{7/2}$, 
proposed as an optical ion clock transition because of its favorable systematic-shift 
properties \cite{yu-24}. Its strong relativistic character also makes this transition 
sensitive to a possible variation of the fine-structure constant, connecting optical 
clock spectroscopy with tests of fundamental constants. The two clock transitions are 
illustrated in Fig. \ref{energy-levels-diag}. Figure \ref{energy-levels-diag}(a) 
shows the $5f_{5/2}\rightarrow5f_{7/2}$ optical clock transition together with the 
two principal cooling schemes, $5f_{5/2}\rightarrow6d_{3/2}$ and $5f_{5/2}\rightarrow6d_{5/2}\rightarrow5f_{7/2}$. 
Figure \ref{energy-levels-diag}(b) shows the nuclear clock transition $
|5f_{5/2},I_g=5/2,F=5,m_F=\pm5\rangle \rightarrow |5f_{5/2},I_m=3/2,F=4,m_F=\pm4\rangle ,$
which connects the nuclear ground and isomeric states through the hyperfine levels of the 
same electronic state \cite{campbell-12}. Thus, the optical and nuclear clocks involve 
distinct transitions but reside within the same $^{229}\mathrm{Th}^{3+}$ system.

The optical-clock properties of $^{229}\mathrm{Th}^{3+}$ were previously studied 
by Yu \textit{et al.} using Dirac-Fock plus core polarization (DFCP) and many-body 
perturbation theory (MBPT) \cite{yu-24}. Their work established the $5f_{5/2}\rightarrow5f_{7/2}$ 
transition as a promising optical clock transition. For the precision required in 
optical clock spectroscopy, however, a more complete treatment of higher-order electron 
correlation and relativistic effects is desirable. The sensitivity to variation of 
$\alpha$ was also evaluated at the Dirac-Hartree-Fock level \cite{flambaum-09}, further 
emphasizing the need for an accurate correlated treatment. The same level of accuracy is 
essential for the nuclear observables, as the nuclear magnetic dipole and electric quadrupole 
moments and changes in the nuclear mean-square charge radius are extracted from calculated 
hyperfine and isotope-shift factors \cite{arup-26}. An accurate description of these properties 
therefore requires a theoretical treatment that can reliably account for the relevant correlation 
and relativistic effects. The nuclear transition can also couple to the electronic system 
through the electron-bridge (EB) process, in which the nuclear excitation is mediated by 
virtual electronic states \cite{porsev-10,bilous-18}. The EB rate therefore depends on 
both the electronic structure and the nuclear transition energy. Previous calculations 
have mainly employed Dirac-Hartree-Fock with random-phase approximation and have considered 
a limited set of electronic pathways, using the previously adopted nuclear transition energy 
of about 7.6 eV. The current value near 8.3 eV \cite{kraemer-23} consequently motivates an 
updated assessment of the EB process, particularly because the nuclear energy enters the 
electronic energy denominators and can alter both the magnitude and stability of the 
enhancement. A systematic relativistic treatment of the M1 and E2 pathways is therefore 
needed to identify electronic channels that combine strong EB enhancement with reduced 
sensitivity to the nuclear transition energy.

In this work, we employ relativistic coupled-cluster theory \cite{mani-17, palki-26, ravi-26} 
to provide a common high-accuracy description of the optical and nuclear clock properties of 
$^{229}\mathrm{Th}^{3+}$. We perform the atomic structure calculation for the ground and 
low-lying levels and calculate transition properties, determine the nuclear magnetic dipole 
and electric quadrupole moments and changes in the nuclear mean-square charge radius from 
hyperfine structure and isotope-shift factors, and evaluate the systematic shifts of the 
$5f_{5/2}\rightarrow5f_{7/2}$ optical clock transition. We further determine its sensitivity 
to variation of the fine-structure constant using correlated relativistic wave functions. 
For the nuclear transition, we calculate M1 and E2 electron-bridge rates through the 
$5f$, $6d$, $7s$, and $7p$ manifolds and examine their dependence on the nuclear transition 
energy. By combining the EB enhancement with its energy sensitivity, we identify favorable 
electronic pathways for coupling to the $^{229} \rm{Th}$ nuclear transition. Together, these 
results establish a consistent relativistic many-body description of $^{229}\mathrm{Th}^{3+}$ 
spanning optical-clock spectroscopy, nuclear properties, fundamental-constant sensitivity, 
and electron-bridge access to the nuclear transition.

%%%%%%%%%% Figure
%%%%%%%%%%%%%%%%%%%%%%%
%%%%%%%%%%%%%%%%%%%%%%%%%%%%%%%%%%%%%%%%%%%%%%%%%%%%%%%%%%%%%%%%%%%%%%%%%%%%%%
%%%%%%%            Section: Results and Discussion                      %%%%%%
%%%%%%%%%%%%%%%%%%%%%%%%%%%%%%%%%%%%%%%%%%%%%%%%%%%%%%%%%%%%%%%%%%%%%%%%%%%%%%
\section{Atomic structure and spectroscopic properties}
We first examine the convergence of the atomic-structure calculations 
with respect to the single-particle basis. 
Gaussian-type orbitals (GTOs) are employed as the single-particle basis in the relativistic 
coupled-cluster calculations. The basis parameters for the occupied orbitals are optimized 
by comparing the corresponding orbital energies with those obtained from numerical B-spline 
\cite{oleg-16} and GRASP2K \cite{jonsson-13} calculations. The resulting comparison for the 
core orbitals is given in Table S1 of the Supplemental Material (SM). The GTO orbital energies 
agree with the numerical values to within 0.001\% at the self-consistent field (SCF) level 
and 0.0001\% at the single-particle level. We then examine the convergence of the calculated 
properties with increasing orbital space. The Breit interaction and vacuum polarization (VP) 
through the Uehling potential are included throughout the calculations. The excitation energies 
converge with an orbital space comprising $20s$, $20p$, $19d$, $19f$, $19g$, $18h$, $14i$, 
and $18j$ orbitals, corresponding to 274 orbitals in total. The transition matrix elements, 
including the magnetic-dipole hyperfine, electric-dipole (E1), magnetic dipole (M1), and 
electric quadrupole (E2) matrix elements, converge with a smaller orbital space comprising 
$22s$, $20p$, $19d$, $17f$, $15g$, $10h$, $4i$, and $4j$ orbitals, corresponding to 200 
orbitals. For illustration, the convergence of the excitation energy and magnetic-dipole 
hyperfine matrix element with increasing orbital space is shown in Fig. S1 and S2 of the 
SM respectively.  We therefore employ the 274 orbital basis for the energy and energy-dependent 
calculations, while the 200 orbital basis is used for transition amplitudes and other 
properties determined from matrix elements.

%%%%%%%%%%%%%%%%%%%%%%%%%%%%%%%%%%%%%%%%%%%%%
\textit{Energy levels}: The calculated energies of the ground state and 
selected low-lying excited states are presented in Table \ref{energy} at different 
levels of approximation. The final results include the contributions from the Breit 
interaction and VP. Our calculated energies agree well with the experimental values, 
with the difference remaining below 1\% for all the states considered. This agreement 
indicates that the present atomic-structure calculations provide a reliable description 
of the low-lying states of Th$^{3+}$. At the DF level, however, the level ordering 
differs significantly from the experimental ordering, with the $6d_{3/2}$ state 
appearing as the ground state. Electron correlation is therefore essential for 
obtaining the correct level ordering. The DF contribution accounts for 89.2 - 96.6\% 
of the final energies, with the largest contribution of 96.6\% for the $7p_{1/2}$ state. 
The correlation contribution ranges from 3.4\% to 10.9\% and is largest for the $5f_{5/2}$ 
ground state, where it contributes about 11\%. The Breit and VP corrections are relatively 
small, with maximum contributions of $-0.02\%$ to the $5f_{5/2}$ energy and 0.03\% to the 
$7s_{1/2}$ energy, respectively.

%%%%%%%%%%%%%%%%%%%%%%%%%%%%%%%%%%%%%%%%%%%%%%%%%%%%%%
\begin{table}
    \caption{Energies (cm$^{-1}$) of the ground and low-lying excited states of $\rm 
    Th^{3+}$ at different levels of approximation. The 
    contributions arising from the Breit interaction, and VP 
    corrections are also listed. The final recommended values are compared with 
    experimental data.
}
  \label{energy}
  \begin{ruledtabular}
  \begin{tabular}{cccrrcccc}
      States &  {\textrm{DF}} & {\textrm{FSRCC}} & 
      {\textrm{Breit}} & {\textrm{VP}}
      & {\textrm{Total}} &  Expt.  &  Error(\%) \\
      \hline
      $5f_{5/2}$ &  $-206611$  &  $-231769$  &  $46$ &  $46$  & $-231677$  &  $-231065$  & 0.3  \\
      $5f_{7/2}$ &  $-203185$  &  $-227311$  &   $2$ &  $45$  & $-227264$  &  $-226740$  & 0.2  \\
      $6d_{3/2}$ &  $-211799$  &  $-222775$  &   $2$ &  $15$  & $-222758$  &  $-221872$  & 0.4    \\
      $6d_{5/2}$ &  $-207574$  &  $-217439$  &    0  &  $15$  & $-217424$  &  $-216579$  & 0.4     \\
      $7s_{1/2}$ &  $-200271$  &  $-209442$  &  $-4$ & $-63$  & $-209509$  &  $-207935$  & 0.8   \\
      $7p_{1/2}$ &  $-165095$  &  $-172001$  &  $17$ & $-3$   & $-171987$  &  $-170826$  & 0.7  \\
      $7p_{3/2}$ &  $-153572$  &  $-158940$  &  $32$ &  $5$   & $-158903$  &  $-158010$  & 0.6  \\
        \end{tabular}
        \end{ruledtabular}
\end{table}

%%%%%%%%%%%%%%%%%%%%%%%%%%%%%%%%%%%%%%%%%%%%%
%%%%%%%          Lifetime              %%%%%%
%%%%%%%%%%%%%%%%%%%%%%%%%%%%%%%%%%%%%%%%%%%%%

\textit{Lifetime}: The calculated transition rates and lifetimes of 
the $5f_{7/2}$, $6d_{3/2}$, and $6d_{5/2}$ states are summarized in Table \ref{lifetime}. 
The $5f_{7/2}$ state is of particular interest as the excited clock state of the proposed 
Th$^{3+}$ optical atomic clock \cite{yu-24}, while the $6d_{3/2}$ and $6d_{5/2}$ states 
are involved in the cooling transition \cite{zitzer-25}. The transition rates are evaluated 
using the experimental transition energies, and the corresponding lifetimes are obtained from 
the total transition rates. The final calculations include the Breit interaction, VP, and 
perturbative triple excitations. Since experimental lifetimes for these states are not 
available, our results are compared with available theoretical calculations. For the $5f_{7/2}$ 
state, our calculated lifetime is in good agreement with the previous theoretical values 
\cite{yu-24,safronova-06}. The Breit and VP corrections are negligible, while perturbative 
triples change the lifetime by about 0.4\%. A much larger variation is found among the 
theoretical lifetimes of the $6d_{3/2}$ and $6d_{5/2}$ states. The spread in the calculated 
lifetimes of the $6d$ states reflects differences in the treatment of electron correlation 
and relativistic effects. The present nonlinear coupled-cluster calculation includes correlation 
effects to all orders, including nonlinear terms and perturbative triples. In comparison, 
Refs. \cite{safronova-06,safronova-13a} employ the linearized coupled-cluster approach, 
with perturbative triples included only in Ref. \cite{safronova-13a}. The Breit interaction 
is included in all three previous calculations, while VP is included only in the present work. 
In the present calculation, the Breit and VP corrections are small, contributing about 
$-0.02\%$ and $-0.03\%$, respectively, whereas perturbative triples change the lifetimes 
by $-4.5\%$ for $6d_{3/2}$ and $4.3\%$ for $6d_{5/2}$. This highlights the importance 
of higher-order electron-correlation effects in the lifetimes of the $6d$ states.

%%%%%%%%%%%%%%%%%%%%%%%%%%%%%%%%%%%%%%%
%%%%%% Table: Lifetime  %%%%%%%%%%%
%%%%%%%%%%%%%%%%%%%%%%%%%%%%%%%%%%%%%%%
\begin{table*}
\begin{center}
\caption{Calculated transition rates ($A$) and lifetimes ($\tau$) of the low-lying 
states, showing the effects of the Breit interaction, VP, and perturbative triple 
excitations. Previous theoretical results are also included for comparison.
}
\begin{ruledtabular}
\begin{tabular}{cccccccccccc}
  Upper & Lower & Decay & A (s$^{-1}$) & \multicolumn{6}{c}{\rm $\tau$ (ns)} \\
  \cline{5-10} 
    state & state & channel && FSRCC  & Breit &  VP & Triples & Total & Other theory  \\
 \hline
$5f_{7/2}$ & $5f_{5/2}$ & E2 &  2.7272[$-5$] &  1.0026[9] & 0.0 & 0.0 & 0.0040[9] & 1.0066[9] 
           & $1.070[9]^{\rm a}$, $1.068[9]^{\rm b}$, $1.069[9]^{\rm c}$\\
           &            & M1 &  0.9974       &         &     &     &        &        & \\
$6d_{3/2}$ & $5f_{5/2}$ & E1 &  1.1303[6]  &  884.72 & $-0.21$ & $-0.28$ & $-38.04$ & 846.19 
           & $1507^{\rm a}$, $1149^{\rm b}$, $1090^{\rm c}$, $1086(89)^{\rm d}$   \\
$6d_{5/2}$ & $5f_{5/2}$ & E1 &  1.9616[5] & 564.36 & $-0.12$ & $-0.20$ & 25.39 & 589.43 
           & $900^{\rm a}$, $662.6^{\rm b}$, $676^{\rm c}$, $678(46)^{\rm d}$  \\
           &  $5f_{7/2}$ & E1 &  1.5757[6]  &          &  &    &  & &\\
           &  $6d_{3/2}$ & E2 &  1.2775[$-3$]  &          &  &    &  & &\\
           &             & M1 &  1.6865  &          &  &    &  & & \\
 \end{tabular}
\end{ruledtabular}
\begin{tabbing}

$^{\rm a}$Ref.\cite{yu-24}- DFCP, 
$^{\rm b}$Ref.\cite{yu-24}- MBPT, 
$^{\rm c}$Ref.\cite{safronova-06}- CI + all-order, 
$^{\rm d}$Ref.\cite{safronova-13a}- CI + all-order .\\

\end{tabbing}
\label{lifetime}
\end{center}
\end{table*}    
%%%%%%%%%%%%%%%%%%%
%%%%%%%%%%%%%%%%%%%%%%%%%%%%%%%%%%%%%%%%%%%%%
%%%  Hyperfine structure constants       %%%
%%%%%%%%%%%%%%%%%%%%%%%%%%%%%%%%%%%%%%%%%%%%%

\subsection{Nuclear properties from hyperfine structure and isotope shifts}
%%%%%%%%%%%%%%%%%%%%%%%%%%%%%%%%%%%%%%%%%%%
%%%%% Extraction of nuclear moments %%%%%%%
%%%%%%%%%%%%%%%%%%%%%%%%%%%%%%%%%%%%%%%%%%%
\begin{table}
\centering
\caption{Calculated hyperfine factors $A/\mu_I$ (MHz/$\mu_N$) and $B/Q$ (MHz/b) 
for the ground and excited states of $^{229}\mathrm{Th}^{3+}$, with comparisons 
to previous theoretical results. The nuclear magnetic dipole moment $\mu_I$ and 
electric quadrupole moment $Q$ are extracted by combining the calculated hyperfine 
factors with the corresponding experimental hyperfine constants $A$ and $B$, 
respectively. The recommended values of $\mu_I$ and $Q$ are obtained from the 
weighted results and compared with previously reported values in the literature.}
\label{nuclear_moment}
\begin{ruledtabular}
\begin{tabular}{lrrrr}
\multicolumn{5}{c}{Magnetic dipole moment ($\mu_I$)} \\
\hline
\makebox[0.18\columnwidth][l]{Method} & \makebox[0.17\columnwidth][r]{$5f_{5/2}$}
& \makebox[0.17\columnwidth][r]{$5f_{7/2}$} & \makebox[0.17\columnwidth][r] 
{$6d_{3/2}$} & \makebox[0.17\columnwidth][r]{$6d_{5/2}$}  \\
%\hline
\makebox[0.18\columnwidth][l]{DF} & \makebox[0.17\columnwidth][r]{194.91} &
\makebox[0.17\columnwidth][r]{101.13} & \makebox[0.17\columnwidth][r]{324.26}  &
\makebox[0.17\columnwidth][r]{118.96} \\
\makebox[0.18\columnwidth][l]{FSRCC}   & 222.13  & 85.23   & 430.29 & $-41.32$ \\
\makebox[0.18\columnwidth][l]{Breit}   & $-0.06$ & 0     &  0.67  & $-0.23$  \\
\makebox[0.18\columnwidth][l]{VP} & 0.10    & $-0.23$ & 0.78 & $-1.08$ \\
\makebox[0.18\columnwidth][l]{Triples} & $-0.44$ & 0.59 & 0.17 & 0.29  \\
\makebox[0.18\columnwidth][l]{Total $A/\mu_I$} & 221.73 & 85.59 & 431.91 & $-42.34$ \\
\makebox[0.18\columnwidth][l]{Others} & 226.5(4)$\rm ^{a}$ & 84.2(8)$\rm ^{a}$ & 434.2(28)$\rm ^{a}$ & $-30.0(67)$$\rm ^{a}$ \\
\makebox[0.18\columnwidth][l]{} & 229.2$\rm ^{b}$  & 86.1$\rm ^{b}$   & 431.5$\rm ^{b}$  &  $-36.7$$\rm ^{b}$ \\
\makebox[0.18\columnwidth][l]{} & 230.53$\rm ^{c}$  & 87.12$\rm ^{c}$  & 431.85$\rm ^{c}$ & $-23.31$$\rm ^{c}$  \\
\makebox[0.18\columnwidth][l]{} & 224.8(1)$\rm ^{d}$   & 83.6(12)$\rm ^{d}$  & 425.2(48)$\rm ^{d}$  & $-41.6(88)$$\rm ^{d}$ \\
\makebox[0.18\columnwidth][l]{A(Expt.)\cite{campbell-11}} & 82.2(6) & 31.4(7) & 155.3(12) & $-12.6(7)$\\
\makebox[0.18\columnwidth][l]{\;\;\;\;\;\;\;\;\;\;\;\;\cite{zitzer-25}} & 82.0(2)& &  & $-12.9(2)$\\
\makebox[0.18\columnwidth][l]{$\mu_I$} & 0.3698 & 0.3669 & 0.3596 & 0.3047  \\
\hline
%%%%%%%%%%%%%%%%%%%%%%%%%%%%%%%%%%%%%%%%%
\multicolumn{5}{c}{Recommended $\mu_I$ ($\mu_N$)} \\
%\hline
\makebox[0.18\columnwidth][l]{This work} & \multicolumn{4}{c}{0.3503} \\
\makebox[0.18\columnwidth][l]{Others} & \multicolumn{4}{c}{0.3618(12)$^{a}$,\; 0.360(7)$^{b}$,\; 0.359(9)$^{c}$,\; 0.3663(60)$^{d}$ }  ,\\ 
& \multicolumn{4}{c}{0.54$^{e}$,\;  0.45(4)$^{f}$}\\
\hline
\hline 
%%%%%%%%%%%%%%%%%%%%%%%%%%%%%%%%%%%%%%%%%
\multicolumn{5}{c}{Electric quadrupole moment ($Q$)} \\
\hline
\makebox[0.18\columnwidth][l]{Method} & \makebox[0.17\columnwidth][r]{$5f_{5/2}$}
& \makebox[0.17\columnwidth][r]{$5f_{7/2}$} & \makebox[0.17\columnwidth][r] 
{$6d_{3/2}$} & \makebox[0.17\columnwidth][r]{$6d_{5/2}$}  \\
%\hline
\makebox[0.18\columnwidth][l]{DF} & \makebox[0.17\columnwidth][r]{513.70} &
\makebox[0.17\columnwidth][r]{549.72} & \makebox[0.17\columnwidth][r]{596.24}  &
\makebox[0.17\columnwidth][r]{633.53} \\
\makebox[0.18\columnwidth][l]{FSRCC} & 655.09 & 726.12 & 704.29 & 814.65 \\
\makebox[0.18\columnwidth][l]{Breit} & $-1.33$ & $-1.35$ & $-1.03$ & $-0.98$ \\
\makebox[0.18\columnwidth][l]{VP} & $-0.06$ & $-0.06$ & $-0.12$ & 0.09  \\
\makebox[0.18\columnwidth][l]{Triples} & $-5.89$ & $-5.81$ & $-0.21$ & 1.63  \\
\makebox[0.18\columnwidth][l]{Total $B/Q$} & 653.70 & 724.71 & 703.14 & 813.76  \\
\makebox[0.18\columnwidth][l]{Others} & 790(13)$\rm ^{a}$ &  881(15)$\rm ^{a}$ & 778(10)$\rm ^{a}$ & 919(11)$\rm ^{a}$  \\
\makebox[0.18\columnwidth][l]{} & 725$\rm ^{b}$  & 809$\rm ^{b}$  & 738$\rm ^{b}$  &  873$\rm ^{b}$ \\
\makebox[0.18\columnwidth][l]{} & 783$\rm ^{c}$ & 879$\rm ^{c}$ & 758$\rm ^{c}$ & 897$\rm ^{c}$   \\
\makebox[0.18\columnwidth][l]{} & 729(10)$\rm ^{d}$ & 822(13)$\rm ^{d}$   & 728(6)$\rm ^{d}$ & 869(11)$\rm ^{d}$   \\
\makebox[0.18\columnwidth][l]{} & 740$\rm ^{g}$ & 860$\rm ^{g}$ & 690$\rm ^{g}$ &  860$\rm ^{g}$ \\
\makebox[0.18\columnwidth][l]{B(Expt.)\cite{campbell-11}} & 2269(2) & 2550(12) & 2265(9) &  2694(7)\\
\makebox[0.18\columnwidth][l]{{\;\;\;\;\;\;\;\;\;\;\;\;\cite{zitzer-25}}} & 2270.3(18) &  &  &  2695.7(19)\\
\makebox[0.18\columnwidth][l]{$Q$} & 3.47 & 3.52 & 3.22 & 3.31  \\
\hline
%%%%%%%%%%%%%%%%%%%%%%%%%%%%%%%%%%%%%%%%%%%
\multicolumn{5}{c}{Recommended $Q$ (barn)} \\
%\hline
\makebox[0.18\columnwidth][l]{This work} & \multicolumn{4}{c}{3.38} \\
\makebox[0.18\columnwidth][l]{Others} & \multicolumn{4}{c}{2.91(3)$\rm ^{a}$,\; 3.11(6)$\rm ^{b}$,\; 3.11(16)$\rm ^{c}$,\; 2.95(7)$^{d}$ },\\ 
& \multicolumn{4}{c}{4.3(9)$\rm ^{f}$,\; 3.11(2)$\rm ^{g}$,\;  2.80$\rm ^{h}$}\\
\end{tabular}
\begin{tabbing}
\hspace{8mm}\=\hspace{38mm}\kill 

$^{\rm a}$ Ref.~\cite{arup-26}- CCSDT, 
$^{\rm b}$ Ref.~\cite{safronova-13}- LCCSD,  
$^{\rm c}$ Ref.~\cite{li-21}- RCCSD, \\
$^{\rm d}$ Ref.~\cite{porsev-21}- CCSDT,  
$^{\rm e}$ Ref.~\cite{chasman-77}- nuclear model,  
$^{\rm f}$ Ref.~\cite{gerstenkorn-74}- semi- \\empirical method,  
$^{\rm g}$ Ref.~\cite{berengut-09}- DHF + correlation potential.\\ 
$^{\rm h}$ Ref.~\cite{minkov-19}- nuclear model \\

\end{tabbing}
\end{ruledtabular}
\end{table}
%%%%%%%%%%%%%%%%%%%%%%%%%%%%%%%%%%%%%%%
%%%%%%%%%% Figure
\begin{figure*}
\includegraphics[scale = 0.15, angle=-90]{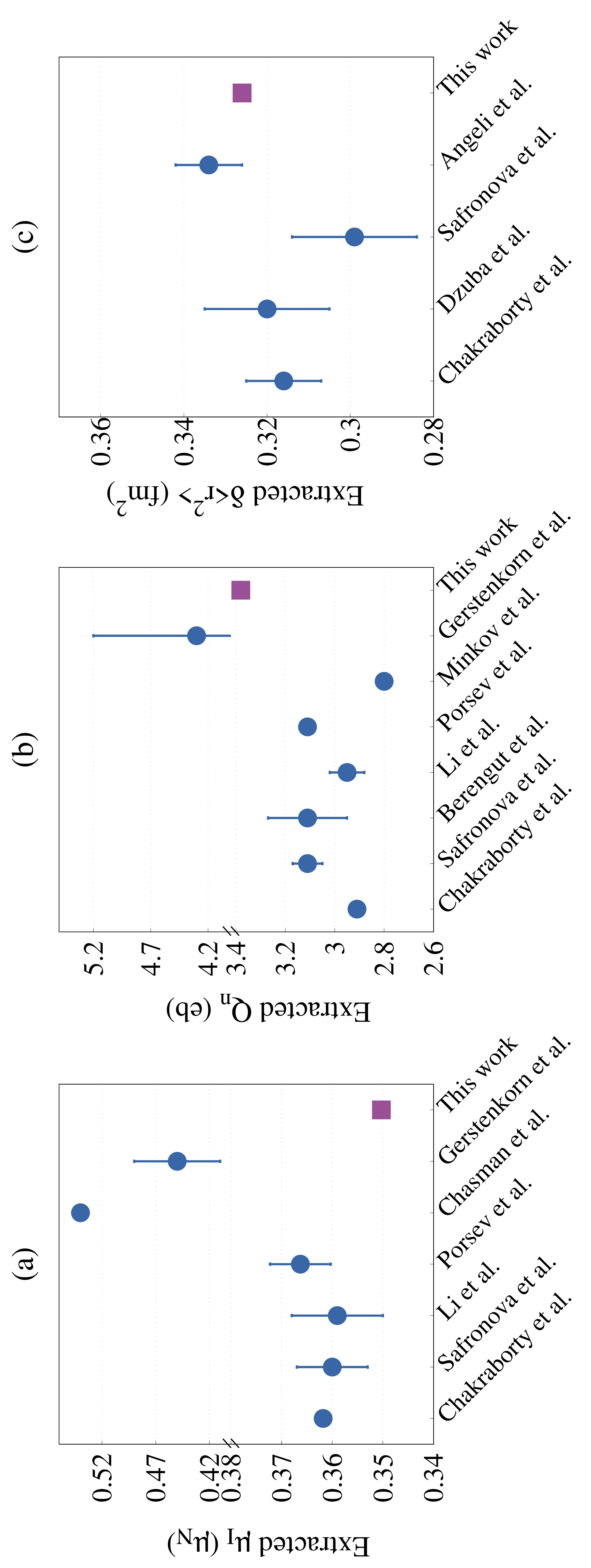}
\caption{Comparison of (a) the nuclear magnetic dipole moment $\mu_I$, 
(b) the nuclear electric quadrupole moment $Q$, and (c) the change in 
the mean-square nuclear charge radius $\delta\langle r^2\rangle^{232,229}$ 
of $^{229}\mathrm{Th}$ from different studies.}
\label{nuclear_moment}
\end{figure*}
%%%%%%%%%%%%%%%%%%%%%%%%%%%%%%%%%%%%%%%%%

The calculated hyperfine interaction factors provide a direct means of extracting 
the nuclear magnetic dipole moment ($\mu_I$) and electric quadrupole moment ($Q$) 
from spectroscopic measurements. We evaluate the ratios $A/\mu_I$ and $B/Q$ for 
the $6d_{3/2}$, $6d_{5/2}$, $5f_{5/2}$, and $5f_{7/2}$ states using the corresponding 
electronic hyperfine matrix elements and the expressions given in Ref. \cite{jonsson_book}. 
The results are summarized in Table \ref{nuclear_moment}, where the DF values are also 
listed to assess the role of electron correlation. The final results include contributions 
from the Breit interaction, VP, and perturbative triple excitations.

For the magnetic dipole interaction, the calculated $A/\mu_I$ factors are in good 
agreement with previous relativistic many-body calculations. Combining these factors 
with the experimentally measured hyperfine constants $A$ \cite{campbell-11,zitzer-25} 
allows $\mu_I$ to be extracted independently from the different electronic states. 
The values obtained from the four states yield a weighted mean of $\mu_I=0.3503,\mu_N$, 
which is consistent with previous experimental and theoretical determinations. The spread 
among the relativistic many-body results can be attributed primarily to differences in 
the treatment of electron correlation and relativistic effects. In particular, the DF 
value obtained in the present work differs from that reported in Ref. \cite{arup-26}. 
Such differences at the DF level can propagate to the correlated hyperfine factors 
through the underlying reference orbitals and orbital energies. The calculations of 
Refs. \cite{arup-26,safronova-13,li-21,porsev-21} employ relativistic coupled-cluster 
based methods similar to the present approach, but differ in their treatment of nonlinear 
terms, triple excitations, and other higher-order correlations. Notably, Refs. \cite{arup-26,porsev-21} 
include full triple excitations, whereas triple excitations are included perturbatively 
in the present calculation. The uncertainty associated with the incomplete treatment of 
triple excitations is therefore incorporated into the uncertainty assigned to the extracted 
nuclear moment. The values reported by Refs. \cite{chasman-77,gerstenkorn-74} show larger 
deviations from the present result. The value of Ref. \cite{chasman-77} is based on a 
nuclear-model description, whereas Ref. \cite{gerstenkorn-74} employs Fourier-transform 
spectroscopy combined with a semi-empirical configuration-mixing analysis. These differences 
reflect the distinct physical models and assumptions underlying the respective determinations.
The Breit, VP, and perturbative-triples corrections to $A/\mu_I$ are at most 0.6\%, 2.6\%, and 
0.7\%, respectively. The largest Breit and VP contributions occur for the $6d_{5/2}$ state, 
while the largest perturbative-triples contribution is found for the $5f_{7/2}$ state. 
Although these corrections are relatively small, their inclusion is important for the reliable 
extraction of nuclear moments from high-precision hyperfine measurements.

%%%%%%%%%%%%%%%%%%%%%%%%%%%%%%%%%%%%%%
The nuclear electric quadrupole moment can be extracted analogously by combining 
the calculated $B/Q$ factors with the experimentally measured hyperfine constants 
$B$ \cite{campbell-11,zitzer-25}. The resulting values are listed in Table 
\ref{nuclear_moment} along with previous theoretical and experimental values 
reported in literature. In contrast to the magnetic dipole moment, the reported 
values of $Q$ exhibit a substantially larger spread, ranging from 2.80 b \cite{minkov-19} 
to 4.3(9) b \cite{gerstenkorn-74}. The differences between the present results and 
the available theoretical values can likewise be traced to differences in the 
underlying reference states and in the treatment of electron correlation, relativistic 
effects, and higher-order excitations. The present extracted value lies within the 
range of recent relativistic many-body calculations. For the $B/Q$ factors, the 
largest Breit, VP, and perturbative-triples corrections are $-0.2\%$, $-0.02\%$, 
and $-0.9\%$, respectively. Thus, as for the magnetic dipole interaction, these 
higher-order corrections are relatively small, but their inclusion provides a 
consistent and more complete treatment of the hyperfine interaction.

%%%%%%%%%%%%%%%%%%%%%%%%%%
The same electronic-structure calculations also provide the isotope-shift factors 
required to extract changes in the nuclear charge radius. We have used our in-house 
relativistic coupled-cluster code to calculate the isotope-shift factors \cite{palki-26,ravi-26}. 
The calculated field-shift constants $F$ for the $5f_{5/2}$, $5f_{7/2}$, $6d_{3/2}$, 
and $6d_{5/2}$ states are listed in Table \ref{rms_radius}, including Breit and VP 
contributions. The latter contributes about $1.1\%$, whereas the Breit contribution 
is below $0.006\%$. Previous theoretical results are also included for comparison. 
The relatively small spread among the reported values reflects differences in the 
many-body treatments employed, with Ref. \cite{dzuba-23} using configuration 
interaction and Ref. \cite{si-25} employing a combined SD+CI approach. In contrast 
to the finite-field treatment used in Ref. \cite{arup-26}, we determine the isotope-shift 
factors using an analytic-response RCC approach, in which the first-order perturbed 
RCC equations are solved directly. This avoids numerical differentiation with 
respect to the perturbation parameter and explicitly accounts for the first-order 
response of the correlated wave function \cite{sahoo_2025}.

Although the field shift is expected to dominate in this heavy system, mass-shift 
contributions can be relevant at the present level of precision \cite{safronova-18a,arup-26}. 
We therefore calculate both the normal and specific mass shift factors. The resulting 
total mass shift factors, $M_s=K_{\rm NMS}+K_{\rm SMS}$, are $-5972$, $-5749$, $256$, 
and $341$ GHz-amu for the $5f_{5/2}$, $5f_{7/2}$, $6d_{3/2}$, and $6d_{5/2}$ states, 
respectively, compared with $-4991$, $-4784$, $985$, and $840$ GHz-amu from Ref. 
\cite{arup-26}. The isotope shift is related to the change in the nuclear 
mean-square charge radius through
\begin{equation}
\delta\nu_{\rm IS}^{AA'} =
M_s\frac{A'-A}{AA'}+
F_s\delta\langle r^2\rangle^{AA'}.
\end{equation}
Using the measured isotope shifts of the $5f_{5/2}-6d_{3/2}$, $5f_{5/2}-6d_{5/2}$, 
and $5f_{7/2}-6d_{5/2}$ transitions \cite{campbell-11}, we obtain a weighted mean 
of $\delta\langle r^2\rangle^{232,229}=0.316$ fm$^2$ from the field-shift contribution 
alone, consistent with previous determinations. Including the mass shift contribution 
gives $\delta\langle r^2\rangle^{232,229}=0.326$ fm$^2$, demonstrating the relevance 
of mass shift effects at the present precision. The latter is consistent with the 
value $0.334(8)$ fm$^2$ reported by Angeli et al. \cite{angeli-13}, which has the 
smallest quoted uncertainty among the available reported values. Using the isomer 
to isotope shift ratio from Ref. \cite{thielking-18}, we further obtain 
$\delta\langle r^2\rangle^{229m,229}=0.0114$ fm$^2$.

A comparison of the nuclear properties extracted from the present calculations is 
shown in Fig. \ref{nuclear_moment}. The three panels summarize the magnetic dipole 
moment $\mu_I$, electric quadrupole moment $Q$, and change in the mean-square nuclear 
charge radius $\delta\langle r^2\rangle$, respectively, together with the corresponding 
values reported in previous studies. The overall consistency of these independent 
determinations demonstrates the ability of the relativistic coupled-cluster approach 
to describe both the electronic hyperfine structure and isotope-shift properties 
of $\mathrm{Th}^{3+}$.

%%%%%%%%%%%%%%%%%%%%%%%%%%%%%%%%%%%%%%
%%%%% Extraction of rms radius %%%%%%%
%%%%%%%%%%%%%%%%%%%%%%%%%%%%%%%%%%%%%%
\begin{table}
\centering
\caption{Calculated field-shift factors and extracted change in the 
mean-square nuclear charge radius $\delta\langle r^2\rangle^{232,229}$ 
of $^{229}$Th, with comparisons to previous available results. The weighted 
mean $\overline{\delta\langle r^2\rangle}$ is obtained by combining the 
calculated isotope-shift factors with measured isotope shifts.}
\label{rms_radius}
\begin{ruledtabular}
\begin{tabular}{lrrrr}

%\multicolumn{5}{c}{Change in mean-square nuclear charge radius ($\delta\langle r^2\rangle^{232,229}$)} \\
%\hline
\makebox[0.18\columnwidth][l]{Method} & \makebox[0.17\columnwidth][r]{$5f_{5/2}$}
& \makebox[0.17\columnwidth][r]{$5f_{7/2}$} & \makebox[0.17\columnwidth][r] 
{$6d_{3/2}$} & \makebox[0.17\columnwidth][r]{$6d_{5/2}$}  \\
\hline
\makebox[0.18\columnwidth][l]{FSRCC} & 51.339 & 49.458 & 20.302 & 18.521 \\
\makebox[0.18\columnwidth][l]{Breit} & 0.002 & 0.0 & 0.001 & 0.0 \\
\makebox[0.18\columnwidth][l]{VP} & 0.565 & 0.544 & 0.223 & 0.204  \\
\makebox[0.18\columnwidth][l]{Total} & 51.906 & 50.002  & 20.526  &  18.725 \\
\makebox[0.18\columnwidth][l]{Others} & 54.1(15)$\rm ^{a}$ & 51.7(12)$\rm ^{a}$ & 21.8(10)$\rm ^{a}$  & 19.5(10)$\rm ^{a}$  \\
   & 55.0(55)$\rm ^{b}$ & 53.0(53)$\rm ^{b}$ & 23.3(23)$\rm ^{b}$ & 20.5$\rm ^{b}$ \\
   & 51.4$\rm ^{c}$  &&& \\
\hline
%\multicolumn{5}{c}{Measured isotope shifts and $\delta\langle r^2\rangle^{232,229}$ (fm$^2$)} \\ 
%%%%%%%%%%%%%%%%%%%%%%%%%%%%%%%%%%%%%%%%
\makebox[0.18\columnwidth][l]{Transition} & \multicolumn{2}{c}{Measured $\nu_{\textrm{IS}}$ (Hz) \cite{campbell-11}} & \multicolumn{2}{c}{$\delta\langle r^2\rangle^{232,229}$ (fm$^2$)} \\
\makebox[0.18\columnwidth][l]{$5f_{5/2}\rightarrow6d_{3/2}$} & \multicolumn{2}{c}{$-9856(10)$} & \multicolumn{2}{c}{0.314} \\
\makebox[0.18\columnwidth][l]{$5f_{5/2}\rightarrow6d_{5/2}$} & \multicolumn{2}{c}{$-10509(7)$} & \multicolumn{2}{c}{0.317} \\ 
\makebox[0.18\columnwidth][l]{$5f_{7/2}\rightarrow6d_{5/2}$} & \multicolumn{2}{c}{$-9890(9)$} & \multicolumn{2}{c}{0.316} \\ 
\hline 
%%%%%%%%%%%%%%%%%%%%%%%%%%%%%%%%%%%%%%%%%%
\multicolumn{5}{c}{$\overline {\delta\langle r^2\rangle}^{232,229}$ (fm$^2$)} \\ 
\makebox[0.18\columnwidth][l]{This work} & \multicolumn{4}{c}{0.316} \\ 
\makebox[0.18\columnwidth][l]{Other values} & \multicolumn{4}{c}{0.316(9)$\rm ^{a}$, 0.320(15)$\rm ^{b}$, 0.299(15)$\rm ^{d}$, 0.334(8)$\rm ^{e}$} \\
\end{tabular}
\begin{tabbing}
\hspace{8mm}\=\hspace{38mm}\kill 

$^{\rm a}$ Ref.~\cite{arup-26}- CCSDT, 
$^{\rm b}$ Ref.~\cite{dzuba-23}- SD + CI,  
$^{\rm c}$ Ref.~\cite{si-25}- CI, \\
$^{\rm d}$ Ref.~\cite{safronova-18a}- CI+all-order,
$^{\rm e}$ Ref.~\cite{angeli-13}- Expt. \\

\end{tabbing}
\end{ruledtabular}
\end{table}
%%%%%%%%%%%%%%%%%%%%%%%%%%%%%%%%%%%%%

%%%%%%%%%%%%%%%%%%%%%%%%%%%%%%
\section{Systematic shifts in $\rm Th^{3+}$ optical atomic clock}

We next assess the systematic shifts of the proposed
$5f_{5/2}\rightarrow5f_{7/2}$ optical clock transition in
$\mathrm{Th}^{3+}$. We consider the dominant perturbations relevant
to an ion clock, including the second-order Zeeman, electric
quadrupole, blackbody-radiation, and excess-micromotion shifts.
The atomic properties required to evaluate these effects are
obtained within our relativistic many-body framework.
%%%%%%%%%%%%%%%%%%%%%%%%%%%%%%%%%%%%%%%%%%%%%%%%%%%%%%
%%%%%%   Table: Polarizability (final values)   %%%%%%
%%%%%%%%%%%%%%%%%%%%%%%%%%%%%%%%%%%%%%%%%%%%%%%%%%%%%%
\begin{table}
    \caption{Electric dipole polarizability (a.u.) of $6d_{3/2}$,
$6d_{5/2}$, $5f_{5/2}$ and $5f_{7/2}$ states using the sum-over-states approach.}
  \label{pol_final}
  \begin{ruledtabular}
\begin{tabular}{lcccc}
Method & $5f_{5/2}$ & $5f_{7/2}$ & $6d_{3/2}$ & $6d_{5/2}$  \\
\hline
Core                  & 6.8585  & 6.8585   & 6.8585 & 6.8585  \\
CCSD                  & 14.9123 & 14.9998  & 1.2130 & 1.4906  \\
CCSD(T)               & 15.2351 & 15.3135  & 0.7525 & 1.1303  \\
CCSD(T) + Breit       & 15.2366 & 15.2897  & 0.7518 & 1.1297  \\
CCSD(T) + Breit + QED & 15.2391 & 15.2925  & 0.7495 & 1.1259  \\
Other theory & 14.33(26)$^{\rm a}$  & 14.60$^{\rm c}$     & 4.53(81)$^{\rm d}$ & 3.67(70)$^{\rm d}$    \\
             & 13$^{\rm b}$         & 14.84(59)$^{\rm d}$ &&    \\
             & 14.16$^{\rm c}$      &&&    \\
             & 14.67(60)$^{\rm d}$  &&&    \\
             & 15.224(33)$^{\rm e}$  &&&     \\
\end{tabular}
\end{ruledtabular}
\begin{tabbing}
$^{\rm a}$Ref.\cite{arup-26}-CCSDT,  
$^{\rm b}$Ref.\cite{campbell-12} - MBPT, 
$^{\rm c}$Ref.\cite{yu-24} - DFCP , 
$^{\rm d}$Ref.\cite{safronova-13a} - \\ LCCSD, 
$^{\rm e}$Ref.\cite{keele-13} - Expt. \\
\end{tabbing}

\end{table}

%%%%%%%%%%%%%%%%%%%%%%%%%%%%%

\textit{Blackbody radiation shift}:  Blackbody radiation (BBR) produces 
an ac Stark shift of the clock transition through the electric field of the surrounding 
thermal radiation. In the static approximation, the BBR shift of the $5f_{5/2}\rightarrow5f_{7/2}$ 
transition is $\Delta\nu_{\rm BBR}(T) =-\frac{1}{2h}\langle E^2(T)\rangle\Delta\alpha_0,$ 
where $\Delta\alpha_0=\alpha_0^{e}-\alpha_0^{g}$ is the differential scalar 
electric-dipole polarizability and $\langle E^2(T)\rangle=(831.9~{\rm V/m})^2\left(\frac{T}{300~{\rm K}}\right)^4 .$
We calculate the static scalar polarizabilities of the relevant Th$^{3+}$ states 
using relativistic coupled-cluster theory and experimental excitation energies 
in the sum-over-states evaluation. The dominant contributions arise from the 
lowest electric-dipole-allowed intermediate states, while higher-lying states 
provide comparatively small contributions. The calculated scalar polarizabilities 
are summarized in Table \ref{pol_final} together with available theoretical and 
experimental results. For the $5f_{5/2}$ ground state, the present value of 15.2391 
a.u. is consistent with previous theoretical calculations, which range from 13 to 
15.224(33) a.u., and agrees closely with the available experimental determination \cite{keele-13}. 
The previous calculation of Ref. \cite{arup-26} employed CCSDT with full triple 
excitations, whereas the present calculation includes perturbative triples 
together with Breit and VP corrections. Despite the different treatment of 
triple excitations, the present result shows closer agreement with experiment, 
providing an important benchmark for the present many-body treatment. For the 
dominant $6d_{3/2}-5f_{5/2}$ contribution to the $5f_{5/2}$ polarizability, the 
perturbative triples correction is about 4.4\%, whereas the Breit and VP 
contributions are below (0.1\%). For $5f_{7/2}$, the present value of 
15.2925 a.u. is somewhat higher than the previous theoretical values of 
14.60 and 14.84(59) a.u., but remains within a few percent of these 
results. A much larger spread is found for the $6d$ states. We obtain 
0.7495 and 1.1259 a.u. for $6d_{3/2}$ and $6d_{5/2}$, respectively, 
compared with 4.53(81) and 3.67(70) a.u. from previous calculations. 
No experimental polarizabilities are available for these states. The 
difference is particularly sensitive to the cancellation among individual 
sum-over-states contributions. The dominant transitions from the 6d 
states to the lower-lying 5f states have negative energy denominators 
and therefore contribute negatively to the polarizability. The 5f - 6d 
E1 matrix elements obtained here are approximately 10-11\% larger than 
those of Ref. \cite{safronova-13a}, enhancing these negative contributions. 
The resulting cancellation with positive contributions from higher-lying 
states can therefore lead to a substantially smaller total 6d polarizability. 
A detailed channel-by-channel analysis is provided in the SM.

For the clock states, we obtain a differential polarizability of
$\Delta\alpha_0=0.0534$ a.u., substantially smaller than the previously 
reported values of $0.44$ a.u. \cite{yu-24} and $0.17(105)$ a.u. \cite{safronova-13a}. 
This small differential polarizability leads to exceptionally weak BBR shifts of
$\Delta\nu_{\rm BBR}=-1.99 \mu{\rm Hz}$ at $77$ K and
$-0.44$ mHz at $297$ K, corresponding to fractional frequency shifts of
$-1.53\times10^{-20}$ and $-3.39\times10^{-18}$, respectively. The latter 
is approximately one order of magnitude smaller than the previously reported 
estimate \cite{yu-24}, demonstrating the intrinsically low sensitivity of the 
proposed Th$^{3+}$ optical clock transition to thermal radiation.

%%%%%%%%%%%%%%%%%%%%%%%%%%%%%%%%%%%%%%%
\textit{Zeeman shift}: An external magnetic field produces a 
Zeeman shift of the hyperfine levels. In the weak-field regime, the shift 
can be expressed as $\Delta E_M=C_{M1}B+C_{M2}B^2,$ where $C_{M1}=\mu_Bg_JM$ 
is the first-order Zeeman coefficient and $C_{M2}$ is the second-order 
coefficient. We consider $M=0$ hyperfine states, for which the first-order 
Zeeman contribution vanishes.

The second-order Zeeman coefficients are determined by the hyperfine level 
structure and the magnetic-dipole coupling between neighboring hyperfine 
levels. Using the calculated hyperfine factors together with the recommended 
nuclear magnetic dipole and electric quadrupole moments in Table \ref{nuclear_moment}, 
we obtain $A(5f_{5/2})=77.67 {\rm MHz},\; A(5f_{7/2})=29.98 {\rm MHz},$ and 
$B(5f_{5/2})=2209.51 {\rm MHz}, \; B(5f_{7/2})=2449.52~{\rm MHz}.$ These values 
are in reasonable agreement with the experimental values of 82.2(6), 31.4(7), 2269(2), 
and 2550(12) MHz, respectively \cite{zitzer-25}. The resulting hyperfine structure 
is used to calculate the second-order Zeeman coefficients for all $M=0$ hyperfine 
levels of the $5f_{5/2}$ and $5f_{7/2}$ states.

For a transition between the ground and excited hyperfine levels, the relevant 
quantity is the differential coefficient $\Delta C_{M2} = C_{M2}^{e}-C_{M2}^{g},$
which gives the clock-frequency shift $\Delta\nu_Z=\Delta C_{M2}B^2.$ Among the 
considered $M=0$ hyperfine components, the $5f_{5/2}(F=5,M=0)\rightarrow5f_{7/2}(F=6,M=0)$ 
transition exhibits the smallest $\left|\Delta C_{M2}\right|$, with
$\Delta C_{M2}=-33.22~{\rm Hz/mT^2}.$ We therefore select this hyperfine 
component for the optical clock analysis. For a typical magnetic field of 
$B=1~\mu{\rm T}$, this corresponds to a fractional frequency shift of 
$\frac{\Delta\nu_Z}{\nu_{\rm clock}}=-2.56\times10^{-19},$ which is 
approximately one order of magnitude smaller than the value reported 
in Ref. \cite{yu-24}. The reduced sensitivity results from the small 
differential $C_{M2}$ for the selected hyperfine component. The difference 
from Ref. \cite{yu-24} is primarily associated with the different hyperfine 
constants $A$ and $B$, which determine the hyperfine level separations entering 
the second-order Zeeman coefficient. The use of different many-body approaches, 
namely coupled-cluster theory in the present work and the DFCP and MBPT methods 
of Ref. \cite{yu-24}, may also contribute to the difference. The coupled-cluster 
approach provides a more comprehensive treatment of electron correlation through 
the systematic inclusion of core and valence correlation effects, including 
higher-order excitations beyond those treated in the DFCP and MBPT approaches. 
The complete set of calculated $C_{M2}$ coefficients for the $M=0$ hyperfine 
levels is provided in the SM.

%%%%%%%%%%%%%%%%%%%%%%%%%%%%%%%%%%%%%%%%%%%%%%%%%%%%%%
%%%%%%     Table: Electric quadrupole moment   %%%%%%%
%%%%%%%%%%%%%%%%%%%%%%%%%%%%%%%%%%%%%%%%%%%%%%%%%%%%%%
\begin{table}
    \caption{The electric quadrupole moment (|e| a$_{0}^{2}$) of the low lying states 
    of $\rm Th^{3+}$.}
  \label{quadrupole_moment}
  \begin{ruledtabular}
  \begin{tabular}{ccccccc}
      States &  DF  &  FSRCC  &  Breit + VP   &  Triples   &  Total  &  Others \\
      \hline    
      $6d_{3/2}$ & $1.4883$ &  $1.3369$  & $0.0004$ &  $-0.0053$ 
                 & $1.3320$ &    \\
      $6d_{5/2}$ & $2.2460$ &  $2.0384$  & $0.0004$ &  $-0.0041$ 
                 & $2.0347$ &    \\
      $5f_{5/2}$ & $0.8803$ &  $0.6487$  & $0.0004$ &  $-0.0071$ 
                 & $0.6420$ &  0.624(14)$\rm ^{a}$  \\
                 &&&&&& 0.6237$\rm ^{b}$ \\
                 &&&&&& 0.614(9)$\rm ^{c}$ \\
                 &&&&&& 0.54(4)$\rm ^{d}$ \\
                 &&&&&& 0.5931(14)$\rm ^{e}$ \\
      $5f_{7/2}$ & $1.0749$ &  $0.7983$  & $0.0004$ &  $-0.0072$ 
                 & $0.7915$ &  0.7815$\rm ^{b}$  \\
      
        \end{tabular}
        \end{ruledtabular}
        \begin{tabbing}

$^{\rm a}$Ref.\cite{safronova-13}-LCCSD, 
$^{\rm b}$Ref.\cite{yu-24}-DFCP, 
$^{\rm c}$Ref.\cite{arup-26}-CCSDT, 
$^{\rm d}$Ref.\cite{keele-11}-Expt., \\
$^{\rm e}$Ref.\cite{keele-13}-Expt. \\

\end{tabbing}
\end{table}
%%%%%%%%%%%%%%%%%%%%%%%%%%%%%%%%%%%%%%%
\textit{Electric quadrupole shift}: The interaction of the atomic 
electric quadrupole moment with the electric-field gradient of the trapping 
field produces a shift of the clock transition, given by
\begin{equation}
\Delta \nu_Q =-\frac{1}{2h} \Delta\langle Q_0\rangle \frac{\partial \mathscr{E}_z}{\partial z},
\end{equation}
where $ \Delta\langle Q_0\rangle =\langle Q_0\rangle_e-\langle Q_0\rangle_g$
is the difference between the expectation values for the excited and ground 
states, and $Q_0= \sum_i\left(\frac{3}{2}z_i^2-\frac{1}{2}r_i^2 \right).$
The electric quadrupole moment of an electronic state $|\gamma J\rangle$ is 
defined as $\Theta= \langle\gamma J,M_J=J|Q_0|\gamma J,M_J=J\rangle.$
We calculate the quadrupole moments of the $5f_{5/2}$, $5f_{7/2}$, $6d_{3/2}$, 
and $6d_{5/2}$ states using relativistic coupled-cluster theory. The calculated 
values are summarized in Table \ref{quadrupole_moment} along with available 
theoretical and experimental results. For the $5f_{5/2}$ ground state, our 
result is consistent with previous theoretical calculations, but is about 
19\% larger than the RESIS value of 0.54(4) a.u. reported by Keele \textit{et al.} 
\cite{keele-11}. The experimental value was inferred indirectly from the fine 
structure of high-L Rydberg states of $\mathrm{Th}^{2+}$, whose ionic core is 
the $5f_{5/2}$ ground state of $\mathrm{Th}^{3+}$. The extraction of the core 
quadrupole moment therefore depends on the theoretical description of the 
Rydberg-electron-core interaction. In particular, the low-lying 6d states 
give rise to nonadiabatic effects that influence the analysis of the Rydberg 
spectrum \cite{keele-11}. A later rf-RESIS measurement reported a value of 
0.5931(14) a.u. \cite{keele-13}, obtained from high-L Rydberg levels using 
an analysis that accounts for these nonadiabatic effects \cite{keele-13}. 
The difference between our theoretical value and the original RESIS result 
should therefore be considered in the context of the indirect experimental 
extraction and its associated modeling of the Rydberg-core interaction. 
For the $5f_{7/2}$ state, our result is in good agreement with the available 
theoretical value. To account for higher-order correlation and relativistic 
effects, we include perturbative triples, the Breit interaction, and VP 
corrections. For the $5f_{5/2}$ state, these contributions change the 
quadrupole moment by $-1.1$\%, 0.02\%, and 0.05\%, respectively, with 
the perturbative-triples contribution being the dominant correction.

Using the calculated quadrupole moments and a representative electric-field 
gradient of $\frac{\partial\mathscr{E}_z}{\partial z} =500 \mathrm{V/cm^2},$
we obtain a quadrupole shift of $\Delta\nu_Q=0.4685 \mathrm{Hz}$ for the 
$5f_{5/2},F=5,M=0 \rightarrow 5f_{7/2},F=6,M=0$ component. The corresponding 
fractional frequency shift is $\frac{\Delta\nu_Q}{\nu_{\rm clock}}=3.612\times10^{-15}.$ 
Although this hyperfine component has the smallest differential second-order 
Zeeman coefficient among the considered $M=0$ components, the same choice 
does not necessarily minimize the electric quadrupole shift. We therefore 
evaluate the expectation value of $Q_0$ for all allowed hyperfine levels 
of the $5f_{5/2}$ and $5f_{7/2}$ states. The resulting values are provided 
in the SM, providing the quadrupole-shift characteristics of the different 
hyperfine components. 

%%%%%%%%%%%%%%%%%%%%%%%%%%%%%%%%%%%%%%
\textit{Micromotion shift}: In a radio-frequency (rf) Paul 
trap, residual displacement of the ion from the rf null gives rise to excess 
micromotion, which shifts the clock frequency through the rf-induced ac 
Stark and second-order Doppler effects. Following Ref. \cite{dube-13}, 
the fractional Stark contribution can be expressed as
\begin{equation}
\frac{\delta\nu_{\rm EMM}^{\rm S}}{\nu_{\rm clock}} =
-\frac{3k_B T}{2} \frac{\Delta\alpha_S}{h\nu_{\rm clock}}
\frac{m\omega_{\rm sec}^{2}}{e^2},
\end{equation}
where $\Delta\alpha_S$ is the differential scalar polarizability of the 
clock transition and $\omega_{\rm sec}$ is the secular frequency. The 
corresponding second-order Doppler contribution is
\begin{equation}
\frac{\delta\nu_{\rm EMM}^{\rm D}}{\nu_{\rm clock}} =
-\frac{3k_B T}{2mc^2}.
\end{equation}

Our calculated differential scalar polarizability is $\Delta\alpha_S=0.0534$ a.u. 
To estimate the micromotion shift, we consider sympathetic cooling of $\mathrm{Th}^{3+}$ 
by laser-cooled $^{88}\mathrm{Sr}^{+}$ ions in a linear Paul trap, as proposed 
in Ref. \cite{zitzer-25}. Since laser-cooled $^{88}\mathrm{Sr}^{+}$ ions can 
reach temperatures of 0.73(12) mK \cite{steinel-23}, we conservatively 
assume $T=1$ mK for $^{229}\mathrm{Th}^{3+}$. We use a secular frequency 
of $\omega_{\rm sec}\simeq2$ MHz, consistent with the value reported 
for $^{229}\mathrm{Th}^{3+}$ in Ref. \cite{campbell-11}.

Using these parameters and the experimental clock frequency, we obtain $
\frac{\delta\nu_{\rm EMM}^{\rm S}}{\nu_{\rm clock}}=-1.2572\times10^{-23}$
and $\frac{\delta\nu_{\rm EMM}^{\rm D}}{\nu_{\rm clock}} =-6.06\times10^{-19}.$
The micromotion-induced Stark contribution is therefore negligible compared with 
the second-order Doppler contribution under the assumed conditions. Our Stark 
contribution is also smaller than the value reported in Ref. \cite{yu-24}, 
consistent with the substantially smaller differential scalar polarizability 
obtained in the present work, 0.0534 a.u., compared with 0.44 a.u. in Ref. \cite{yu-24}.

Overall, the systematic-shift analysis demonstrates that the $5f_{5/2}\rightarrow5f_{7/2}$ 
transition in $^{229}\mathrm{Th}^{3+}$ offers a favorable platform for an optical atomic
clock. The evaluated shifts establish the relevant limitations under experimentally 
realistic conditions. We next examine the sensitivity of this transition to variations 
of fundamental constants.

%%%%%%%%%%%%%%%%% Sensitivity Coefficient %%%%%%%%%%%%%%%%%%%%%%
\begin{table}
    \caption{Relativistic sensitivity coefficients $q$ (in cm$^{-1}$) and 
    dimensionless enhancement factors $K_{\alpha}$ for the low lying 
    transitions in $\rm Th^{3+}$. $q_{\rm fit}^{\rm CCSD}$ denote the sensitivity coefficients 
    obtained using the linear-fit approaches at the CCSD level of theory. The uncertainties quoted 
    for $q_{\rm fit}^{\rm CCSD}$ correspond to the asymptotic standard errors of 
    the fitted slopes. The final recommended values, $q_{\rm final}$, include the 
    contributions arising from the Breit interaction and VP effect.
}
  \label{sensitivity_alpha}
  \begin{ruledtabular}
  \begin{tabular}{cccccc}
      States  & {\textrm{$q_{\rm fit}^{\rm CCSD}$}} & Breit + VP & \multicolumn{2}{c}{\textrm{$q_{\rm final}$}} & $K_{\alpha} = 2q/\omega_{0}$ \\
      \cline{4-5}
      &&& Present work & Others$\rm ^{a}$ & \\
      \hline
      $5f_{5/2}$ &  0                &   0     &     0     &   0   &   0       \\
      $5f_{7/2}$  &  2590$\pm$47       &  149    &   2739     &  2900   &   1.2      \\
      $6d_{3/2}$ &  $-38255$$\pm$29   &   0     &  $-38255$     & $-39000$   &  $-8.5$       \\
      $6d_{5/2}$  &  $-33969$$\pm$3   &  $-20$  &  $-33989$     & $-34300$  &   $-4.7$       \\
      $7s_{1/2}$ &  $-75183$$\pm$222 &  $-188$ &  $-75371$     & $-75300$ &   $-6.8$      \\
      $7p_{1/2}$   &  $-66698$$\pm$152  &  $-113$ &  $-66811$     &  $-67000$   &   $-2.2$      \\
      $7p_{3/2}$  &  $-48846$$\pm$3   &  $-63$  &  $-48909$     &  $-48900$   &   $-1.3$     \\
        \end{tabular}
        \end{ruledtabular}
        \begin{tabbing}

$^{\rm a}$Ref.\cite{flambaum-09}-DHF + $\Sigma$ (Dirac-Hartree-Fock + self-energy operator). \\

\end{tabbing}
\end{table}
%%%%%%%%%%%%%%%%%%%%%%%%%

%%%%%%%%%%%%%%%%%%%%%%%%%%%%%%%%%%%%%%%%%%%%%%%%%%%%

\section{Sensitivity to Alpha variation}

The relativistic sensitivity coefficients $q$ and enhancement factors 
$K_{\alpha}$ for transitions from the $5f_{5/2}$ ground state to the 
low-lying excited states are presented in Table \ref{sensitivity_alpha}. 
The coefficient $q$ characterizes the absolute frequency response to a 
variation of the fine-structure constant, while the enhancement factor 
$ K_{\alpha}=\frac{2q}{\omega}$ quantifies the corresponding fractional 
sensitivity. The sensitivity coefficients are determined from the dependence 
of the transition frequency on $ x=\left(\frac{\alpha}{\alpha_{\rm lab}}\right)^2-1.$
Transition energies were calculated for several values of $x$ around $x=0$, 
and the resulting frequencies exhibit a linear dependence over the investigated 
range, as shown in the SM. The $q$ coefficients are therefore obtained from 
the slopes of linear fits to $\omega(x)$. The final values include the 
contributions from the Breit interaction and VP. For the $5f_{7/2}$ clock 
state, these corrections modify the CCSD value of $q$ by at most 2.1\% and 
3.7\%, respectively.

The calculated $q$ coefficients show substantial variation among the 
low-lying transitions. The $5f_{5/2}\rightarrow7s_{1/2}$ transition has 
the largest $|q|$, whereas the $5f_{5/2}\rightarrow6d_{3/2}$ transition 
exhibits the largest enhancement factor $K_{\alpha}$. These quantities 
characterize different aspects of the relativistic sensitivity: $q$ 
measures the absolute frequency response, while $K_{\alpha}$ determines 
the fractional response and is therefore the more relevant quantity for 
searches for a variation of the fine-structure constant. The 
$5f_{5/2}\rightarrow5f_{7/2}$ clock transition is the only transition 
considered here with a positive $q$ coefficient, with our calculated 
value of 1.2, which is in good agreement with the value reported in 
\cite{yu-24}. Together with its favorable systematic-shift properties, 
its relativistic sensitivity makes this transition attractive for 
precision tests of possible variations of fundamental constants.
To assess the reliability of the calculated sensitivity coefficients, 
we compare the corresponding excitation energies with the available 
experimental values. The calculated energies reproduce the experimental 
levels to within approximately 1\%, providing a measure of the quality 
of the underlying electronic-structure description. The present calculation 
incorporates electron-correlation effects through the relativistic 
coupled-cluster method, together with Breit and VP corrections, whereas 
the previously reported $q$ values of Ref. \cite{flambaum-09} were obtained 
at the Dirac-Hartree-Fock level. The present results therefore provide a 
more complete treatment of the relativistic response of the low-lying 
$5f_{5/2}$ based transitions.
%%%%%%%%%%%%%%%%%%%

%%%%%%%%%%%%%%%%%%%%%%%
\section{Electron-bridge coupling to the nuclear transition}

\begin{figure}
\includegraphics[scale = 0.80, angle=0]{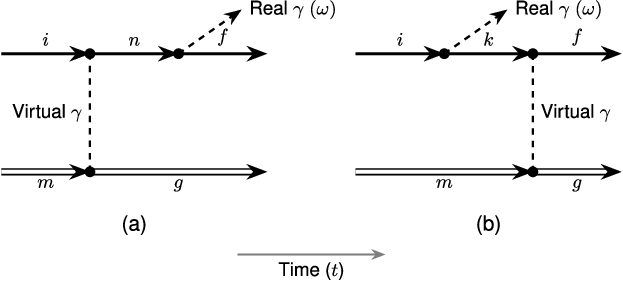}
\caption{Schematic representation of the electron-bridge process in 
$^{229}\mathrm{Th}^{3+}$. The electronic and nuclear transitions are 
shown by the single and double solid lines, respectively, while the 
dashed line represents the emitted photon. The two diagrams correspond 
to the two time orderings of the electronic E1 transition and the 
nuclear-electronic interaction.}
\label{schematic}
\end{figure}

The low-energy nuclear transition of $^{229}\mathrm{Th}$ can be coupled to 
the electronic degrees of freedom through the electron-bridge (EB) process. 
In this process, the nuclear excitation or de-excitation is accompanied by 
an electronic transition, with the atomic electrons mediating the interaction 
between the nucleus and the electromagnetic field. The EB mechanism can 
therefore enhance the otherwise weak radiative nuclear transition and provides 
an electronic pathway for probing the nuclear transition in $^{229}\mathrm{Th}^{3+}$. 
For the electronic transitions considered here, the initial and final states have 
opposite parity, allowing the real photon to be emitted through an electric-dipole 
(E1) transition. The EB process can consequently be viewed as an electronic E1 
transition accompanied by the nuclear transition between the isomeric and ground 
states. A schematic representation of the EB process is shown in Fig. \ref{schematic}. 
The two time orderings correspond to the two possible sequences of the electronic $E1$ 
transition and the nuclear-electronic interaction. In one pathway, the electronic 
transition occurs first and is followed by the nuclear transition, while in the 
other pathway the nuclear-electronic interaction precedes the electronic photon 
emission. Both contributions enter coherently into the EB amplitude. 

%%%%%%%%%% Figure
%%%%%%%%%%%%
Following the formalism of Refs. \cite{porsev-10,bilous-18}, we characterize 
the EB process by the enhancement factor $\beta$, defined as the ratio of the 
EB rate to the corresponding radiative nuclear-transition rate. For nuclear 
magnetic-dipole ($M1$) and electric-quadrupole ($E2$) transitions, the 
enhancement factors are given by
\begin{equation}
    \beta_{M1} = \left(\frac{\omega}{\omega_N}\right)^3 
    \frac{1}{3(2J_{i} + 1)}(G_1^{(1)} + G_{12}^{(1)} + G_2^{(1)} )
\end{equation} 
\begin{equation}
    \beta_{E2} = \left(\frac{\omega}{\omega_N}\right)^3 \frac{1}{k_N^2}
    \frac{4}{(2J_{i} + 1)}(G_1^{(2)} + G_{12}^{(2)} + G_2^{(2)} )
\end{equation} 
where $J_i$ is the angular momentum of the initial electronic state, $\omega$ 
is the energy of the emitted photon, $\omega_N$ is the nuclear transition 
energy, and $k_N=\omega_N/c$. The quantities $G_1^{(K)}$ and $G_2^{(K)}$ 
correspond to the two time orderings of the EB process, while $G_{12}^{(K)}$ 
represents their interference. Their explicit expressions in terms of the 
electronic $E1$ and nuclear-electronic $M1$ or $E2$ matrix elements are given in the SM.

%%%%%%%%%% Figure
\begin{figure}
\includegraphics[scale = 0.27, angle=0]{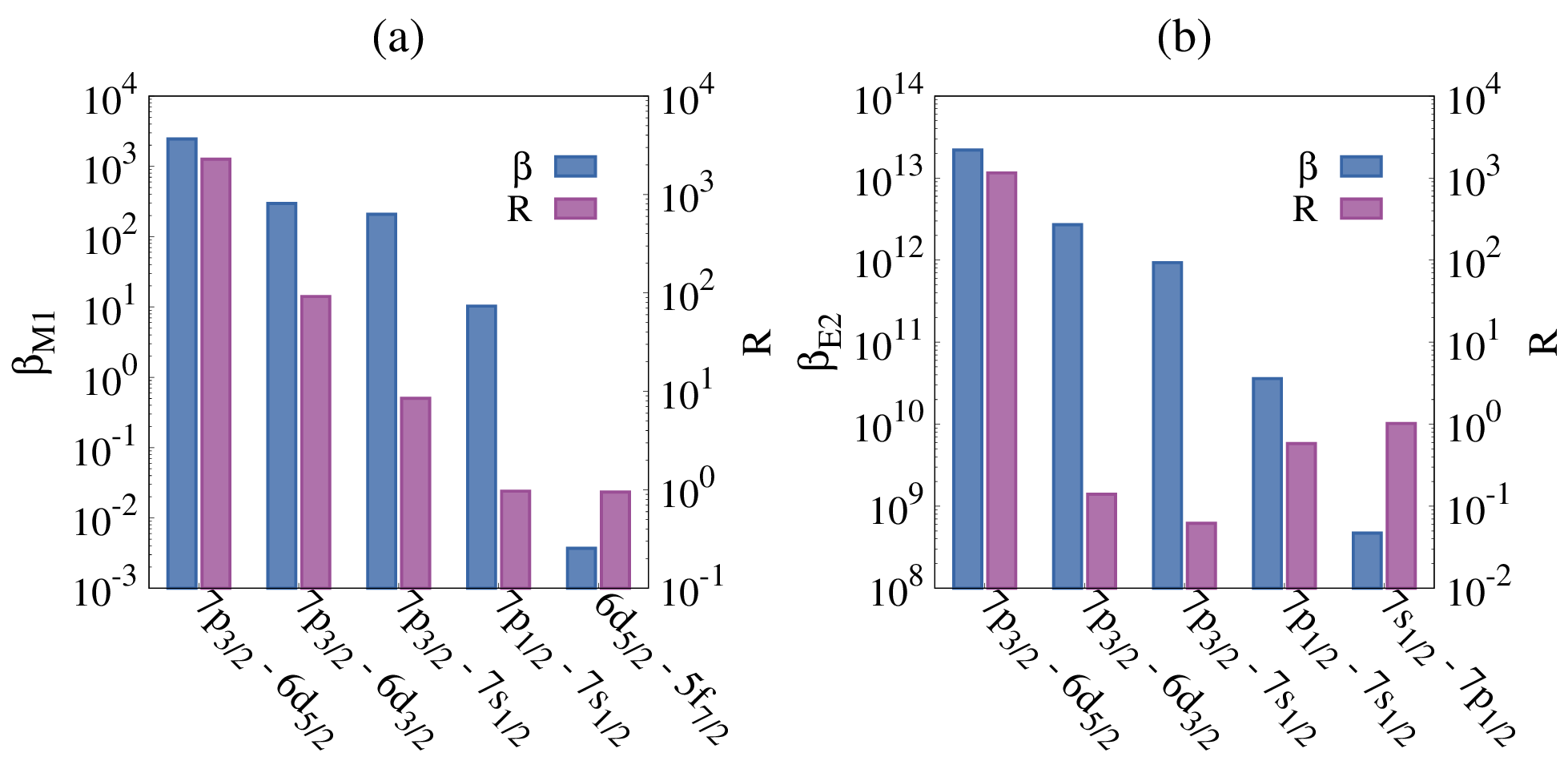}
\caption{Enhancement factors for the electronic-bridge (EB) process through 
different electronic transition channels for (a) M1 and (b) E2 transitions. 
The left and right axes show the absolute enhancement factor $\beta(8.3\,\mathrm{eV})$ 
and the ratio $R=\beta(8.3\,\mathrm{eV})/\beta(7.6\,\mathrm{eV})$, respectively.}
\label{eb_analysis}
\end{figure}
%%%%%%%%%%%%%%%%%%%%%%

The enhancement factors were evaluated for the $5f_{5/2}$, $5f_{7/2}$, 
$6d_{3/2}$, $6d_{5/2}$, $7s_{1/2}$, $7p_{1/2}$, and $7p_{3/2}$ electronic 
states using the coupled-cluster matrix elements calculated in this work. 
Experimental energies of the low-lying electronic states were used in the 
energy denominators. The recently determined nuclear transition energy of 
$8.3$ eV \cite{tiedau-24} is adopted as the primary value in the present 
analysis, while $7.6$ eV is also considered to facilitate comparison with 
the earlier calculations of Refs. \cite{porsev-10,bilous-18}. We quantify 
the dependence of the enhancement factor on the adopted nuclear transition 
energy through
\begin{equation}
R= \frac{\beta(8.3\; \mathrm{eV})}{\beta(7.6\; \mathrm{eV})}.
\end{equation}
As a benchmark, we first consider the $7s_{1/2}\rightarrow7p_{1/2}$ 
electronic channel, which was identified in Ref. \cite{porsev-10} as 
a particularly strong EB pathway. At 7.6 eV, we obtain $\beta_{M1}=3.4631$, 
which is approximately 5.5\% and 6.6\% smaller than the values reported in 
Refs. \cite{porsev-10} and \cite{bilous-18}, respectively. When the nuclear 
transition energy is increased to 8.3 eV, the corresponding enhancement 
factor increases to 6.7912, demonstrating the appreciable energy dependence 
of this channel. In contrast, the E2 enhancement factor at 7.6 eV differs 
from the values reported in Refs. \cite{porsev-10,bilous-18} by only about 
1.5\%, and exhibits a comparatively weaker dependence on the nuclear transition 
energy. The differences from previous calculations can be attributed to the 
electronic-structure treatment, as the present work employs coupled-cluster 
matrix elements for the electronic E1 transition and the nuclear-electronic 
multipole operators, thereby incorporating electron-correlation effects in 
a consistent manner.

To the best of our knowledge, EB decay rates involving the
$5f_{7/2}$, $7p_{1/2}$, and $7p_{3/2}$ states have not been
reported previously. These additional electronic pathways are of
particular interest because they give rise to some of the largest
enhancement factors and, for selected transitions, a favorable
balance between enhancement and sensitivity to the adopted nuclear
transition energy. The enhancement factors therefore vary substantially 
with the choice of electronic transition. As shown in Fig. \ref{eb_analysis}, 
the selected electronic transition channels illustrate three distinct regimes 
of enhancement and sensitivity to the nuclear transition energy. The first 
three channels, $7p_{3/2}\rightarrow6d_{5/2}$, $7p_{3/2}\rightarrow6d_{3/2}$, 
and $7p_{3/2}\rightarrow7s_{1/2}$, exhibit large enhancement factors but 
also a stronger dependence on the adopted nuclear transition energy. The 
largest enhancement is obtained for the $7p_{3/2}\rightarrow6d_{5/2}$ 
channel, for which we find $\beta_{M1}=2455.0232, \beta_{E2}=2.2\times10^{13}$ 
at 8.3 eV. The dominant contribution for both nuclear multipolarities 
arises from the intermediate $8p_{3/2}$ state through
$7p_{3/2}\xrightarrow{D}8p_{3/2}\xrightarrow{\mathrm{HFS}}6d_{5/2},$
with the $G_1$ term associated with this time ordering providing the 
dominant contribution, while $G_{12}$ and $G_2$ giving relatively small corrections. 
The $7p_{1/2}\rightarrow7s_{1/2}$ channel represents a more favorable balance 
between the enhancement factor and its dependence on $\omega_N$. For the 
M1 process, this channel gives $\beta_{M1}=10.3201$ with R=0.9706, corresponding 
to a substantial enhancement with comparatively weak sensitivity to the adopted 
nuclear transition energy. The remaining channels shown in the figure exhibit 
the opposite trend, with weaker dependence on $\omega_N$ but comparatively 
smaller enhancement factors. In particular, the $6d_{5/2}\rightarrow5f_{7/2}$ 
channel for the M1 process and the $7s_{1/2}\rightarrow7p_{1/2}$ channel for 
the E2 process fall in this regime. For the latter, we obtain 
$\beta_{E2}=4.7\times10^{8}$ with R=1.0217. In comparison, the 
$7p_{1/2}\rightarrow7s_{1/2}$ channel gives a much larger E2 
enhancement of $3.6\times10^{10}$, but its R=0.5806 indicates a 
substantially stronger dependence on $\omega_N$. The complete set of 
calculated electronic channels and corresponding enhancement factors 
is provided in the SM.

Considering both the magnitude of the enhancement and its sensitivity 
to the nuclear transition energy, we select the $7p_{1/2}\rightarrow7s_{1/2}$ 
transition as the $M1$ EB pathway and the $7s_{1/2}\rightarrow7p_{1/2}$ 
transition as the $E2$ EB pathway. The selected M1 channel has $\beta_{M1}=10.3201, 
R=0.9706,$ while the selected (E2) channel has $\beta_{E2}=4.7\times10^{8}, R=1.0217.$ 
Thus, the selected pathways provide a balance between enhancement of the nuclear 
transition and reduced sensitivity to the uncertainty in the adopted nuclear 
transition energy.

%%%%%%%%%%%%%%%%%%%%%%%%%%%%%%%%%%%%%%%%%%%%%%%%%%%%%%%%%%%%%%%%%%%%%
%%%%%%%   Section: Theoretical uncertainty                     %%%%%%
%%%%%%%%%%%%%%%%%%%%%%%%%%%%%%%%%%%%%%%%%%%%%%%%%%%%%%%%%%%%%%%%%%%%%
\section{Theoretical uncertainty} 

 We estimate the theoretical uncertainties following the procedure established 
 in Ref. \cite{ravi-26, palki-26a}, which accounts for the effects of 
 basis-set truncation, truncation of the dressed operator, perturbative 
 triple excitations, and omitted higher-order relativistic and QED 
 contributions. For the present calculations, the resulting uncertainty 
 is estimated to be 1\% for the calculated transition and hyperfine 
 matrix elements. For the polarizabilities, experimental transition 
 energies are used in the sum over states evaluation, so the uncertainty 
 associated with the energy denominators is negligible. We therefore 
 assign a 1\% uncertainty to the calculated polarizabilities and electronic 
 electric quadrupole moments, which is propagated to the corresponding 
 blackbody-radiation, ac-Stark, and electric-quadrupole shifts.

%%%%%%%%%%%%%%%%%%%%%%%%%%%%%%%%%%
%%%%%%%   Section: Conclusion                           
%%%%%%%%%%%%%%%%%%%%%%%%%%%%%%%%%%
\section{Conclusion}

In summary, we have investigated $^{229}\mathrm{Th}^{3+}$ using relativistic 
coupled-cluster theory as a common platform for optical and nuclear clock 
studies. Combining calculated hyperfine and isotope-shift properties with 
precise experimental measurements yields the nuclear magnetic dipole and 
electric quadrupole moments and changes in the mean-square nuclear charge 
radius. The $5f_{5/2}\rightarrow5f_{7/2}$ transition exhibits small differential 
second-order Zeeman and blackbody-radiation shifts, while the 
$5f_{5/2}\rightarrow6d_{3/2}$ transition has a large sensitivity 
coefficient $K_{\alpha}=-8.5$, providing enhanced sensitivity to possible 
variation of the fine-structure constant. For electron-bridge excitation, 
we extend previous DHF+RPA treatments \cite{porsev-10, bilous-18} by 
incorporating electron-correlation effects through relativistic coupled-cluster 
theory and by considering additional pathways involving the $5f_{7/2}$, 
$7p_{1/2}$, and $7p_{3/2}$ states. The EB rates show a strong dependence 
on both the intermediate electronic state and nuclear transition energy. 
Balancing the enhancement with this energy dependence identifies 
$7p_{1/2}\rightarrow7s_{1/2}$ and $7s_{1/2}\rightarrow7p_{1/2}$ as 
favorable M1 and E2 pathways, respectively, with $(\beta,R)=(10.3201,0.9706)$ 
and $(4.7\times10^{8},1.0217)$. These results provide specific electronic 
pathways for efficient access to the low-energy nuclear transition.
The accuracy of the calculated properties is further assessed by including 
Breit and vacuum-polarization corrections and perturbative triples. The 
largest Breit and vacuum-polarization contributions to $A/\mu$ are 0.6\% and 
2.6\%, respectively, for the $6d_{5/2}$ state, while perturbative triples 
modify the $6d_{3/2}$ lifetime by up to 4.5\%. These corrections highlight 
the importance of relativistic and higher-order correlation effects for 
quantitative predictions of the electronic structure. Overall, our results 
establish $^{229}\mathrm{Th}^{3+}$ as a promising system for precision 
optical-clock spectroscopy, searches for variation of the fine-structure 
constant, and electron-bridge access to the $^{229}\mathrm{Th}$ nuclear 
transition.

%%%%%%%%%%%%%%%%%%%%%%%%%%%%%%%%%%%%%
%%%%%%%  Acknowledgements    %%%%%%
%%%%%%%%%%%%%%%%%%%%%%%%%%%%%%%%%%%%%
\begin{acknowledgments}
We would like to thank Suraj Pandey for useful discussions. Palki
acknowledges the fellowship support from UGC (BININ04154142), Govt. of India. One of the authors, 
BKM, acknowledges the funding support from SERB, DST (Grant No. CRG/2022/003845). 
Calculations are performed using the High Performance Computing cluster 
Tejas at the Indian Institute of Technology Delhi and PARAM Rudra, a national 
supercomputing facility at Inter-University Accelerator Centre (IUAC) New Delhi.
\end{acknowledgments}

%%%%%%%%%%%%%%%%%%%%%%%%%%%%%%%%%%
\section*{DATA AVAILABILITY}

The data supporting this study are available within the article.

%%%%%%%%%%%%%%%%%%%%%%%%%%%%%%%%%%%%%%%%%%%%%%%%%%%%%%%%%%%%%%%%%%%%%%%%%%%%%%%
%%%%%%%%%%%                References                    %%%%%%%%%%%%%%%%%%%%%%
%%%%%%%%%%%%%%%%%%%%%%%%%%%%%%%%%%%%%%%%%%%%%%%%%%%%%%%%%%%%%%%%%%%%%%%%%%%%%%%

\bibliography{th3+}

\end{document}

\title{Relativistic coupled-cluster study of $^{229}\mathrm{Th}^{3+}$ for precision 
optical clock, alpha variation, and electron-bridge coupling  
to nuclear transition}

\author{Palki Gakkhar}
\affiliation{Department of Physics, Indian Institute of Technology,
             Hauz Khas, New Delhi 110016, India}

%\author{Ravi Kumar}
%\affiliation{Department of Chemistry, University of Zurich,
%             Switzerland}             

\author{D. Angom}
\affiliation{Department of Physics, Manipur University,
             Canchipur 795003, Manipur, India}

\author{B. K. Mani}
\email{bkmani@physics.iitd.ac.in}
\affiliation{Department of Physics, Indian Institute of Technology,
             Hauz Khas, New Delhi 110016, India}
\maketitle

\section{Basis set and convergence of properties results}

In Table \ref{bspline-en}, we present the single-electron energies of $\rm Th^{3+}$ 
obtained using the Gaussian-type orbital (GTO) basis and compare them with the 
corresponding numerical values calculated using the B-spline basis \cite{zatsarinny-16} 
and GRASP2K results \cite{jonsson-13}.
%%%%%%%%%%%%%%%%%%%%%%%%%%%%%%%%%%%%%%%%%%%%%%%%%
%%  B-Spline energy compared with Gaussian   %%%%
%%%%%%%%%%%%%%%%%%%%%%%%%%%%%%%%%%%%%%%%%%%%%%%%%
\begin{table}
\begin{center}
\caption{Comparison of single-particle and SCF energies (in Hartree) from GTO with
         B-Spline and GRASP2K results. }
\begin{ruledtabular}
\begin{tabular}{cccc}
  Orbitals  & GTO  & B-spline &  GRASP2K \\
 \hline
$1s_{1/2}$  & 4059.65480  & 4059.64998 & 4059.78626   \\
$2s_{1/2}$  &  759.76935  &  759.76728 &  759.79157    \\
$2p_{1/2}$  &  731.11444  &  731.11441 &  731.11615     \\ 
$2p_{3/2}$  &  604.80362  &  604.80378 &  604.80326   \\      
$3s_{1/2}$  &  194.32397  &  194.32350 &  194.32934  \\ 
$3p_{1/2}$  &  181.35068  &  181.35064 &  181.35123  \\
$3p_{3/2}$  &  152.10879  &  152.10881 &  152.108778  \\
$3d_{3/2}$  &  131.52343  &  131.52344 &  131.52343  \\
$3d_{5/2}$  &  125.57097  &  125.57098 &  125.57099 \\ 
$4s_{1/2}$  &   51.40344  &   51.40329 &   51.40479  \\
$4p_{1/2}$  &   45.55936  &   45.55935 &   45.55942  \\ 	       
$4p_{3/2}$  &   37.92610  &   37.92611 &   37.92601  \\ 
$4d_{3/2}$  &   28.53356  &   28.53357 &   28.53348  \\
$4d_{5/2}$  &   27.11084  &   27.11084 &   27.11078 \\
$4f_{5/2}$  &   14.74419  &   14.74419 &   14.74412  \\
$4f_{7/2}$  &   14.38609  &   14.38609 &   14.38603  \\
$5s_{1/2}$  &   12.76969  &   12.76965 &   12.77007  \\
$5p_{1/2}$  &   10.45148  &   10.45148 &   10.45154  \\
$5p_{3/2}$  &    8.70701  &    8.70702 &    8.70703  \\
$5d_{3/2}$  &    5.17736  &    5.17736 &    5.17738  \\
$5d_{5/2}$  &    4.91419  &    4.91419 &    4.91416  \\
$6s_{1/2}$  &    3.23729  &    3.23729 &    3.23735  \\
$6p_{1/2}$  &    2.47093  &    2.47092 &    2.47092  \\
$6p_{3/2}$  &    2.13690  &    2.13690 &    2.13689  \\
\hline
	$E_{\rm SCF}$ & 26508.30739 & 26508.27303 & 26508.64124  \\
\hline
            & $\alpha$    &  $\beta$   &   GTOs    \\
      $s$     &  0.00407    &  1.759     &   40      \\
      $p$     &  0.00430    &  1.807     &   38      \\
      $d$     &  0.00538    &  1.815     &   34      \\
      $f$     &  0.00288    &  1.797     &   28      \\
 \end{tabular}
\end{ruledtabular}
\label{bspline-en}
\end{center}
\end{table}    
%%%%%%%%%%%%%%%%%%%
%%%%%%%%%% Figure
\begin{figure*}
\includegraphics[scale = 0.19, angle=-90]{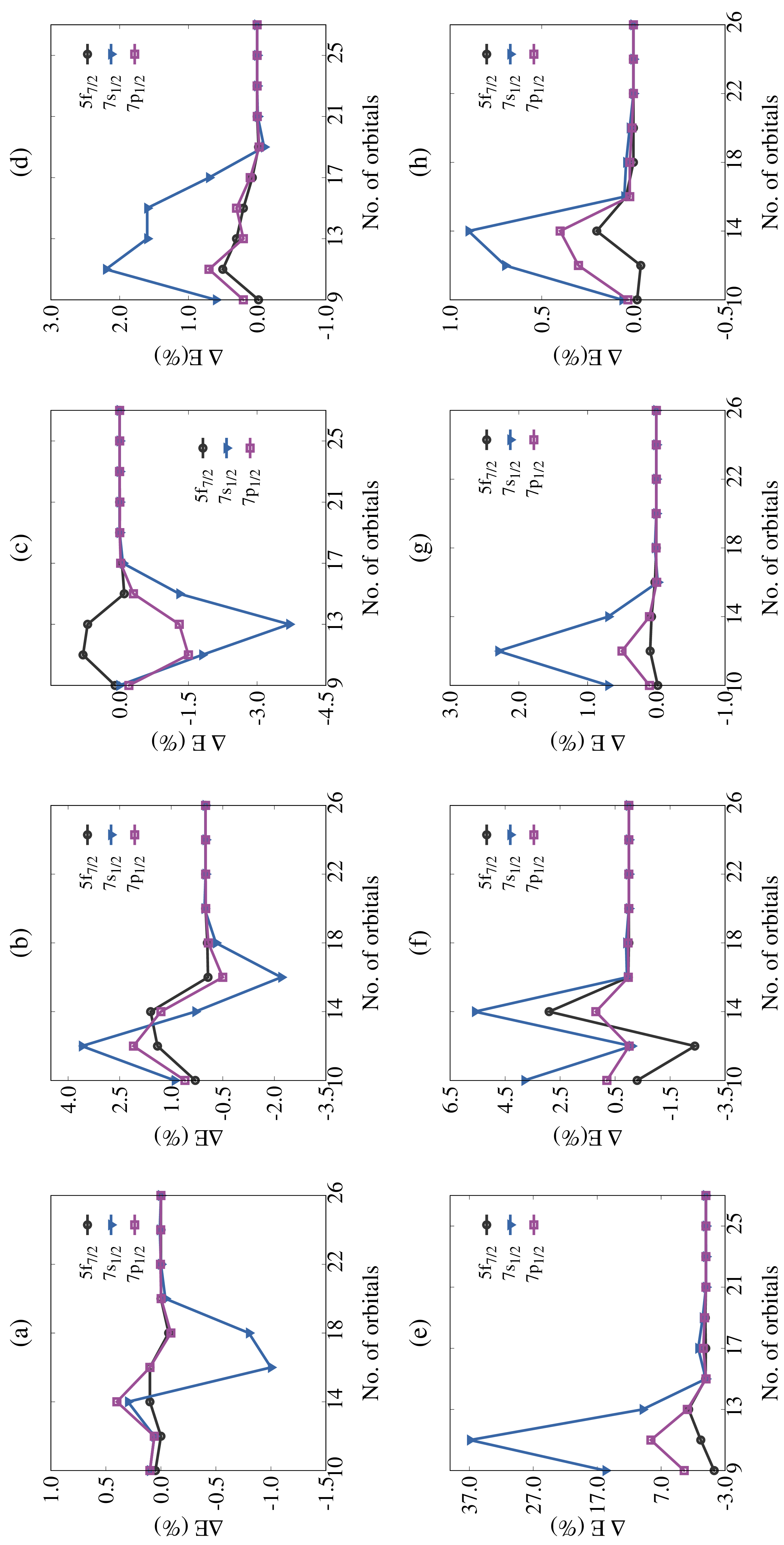}
\caption{Panels ($a$)–($h$) illustrate the basis-set convergence of the excitation 
energies of the $5f_{7/2}$, $7s_{1/2}$ and $7p_{1/2}$ state in $\rm Th^{3+}$. The panels 
correspond to the successive augmentation of orbitals with $s$, $p$, $d$, $f$, $g$, $h$, 
$i$, and $j$ symmetries, respectively.}
\label{conv-diag}
\end{figure*}

%%%%%%%%%% Figure
\begin{figure*}
\includegraphics[scale = 0.20, angle=-90]{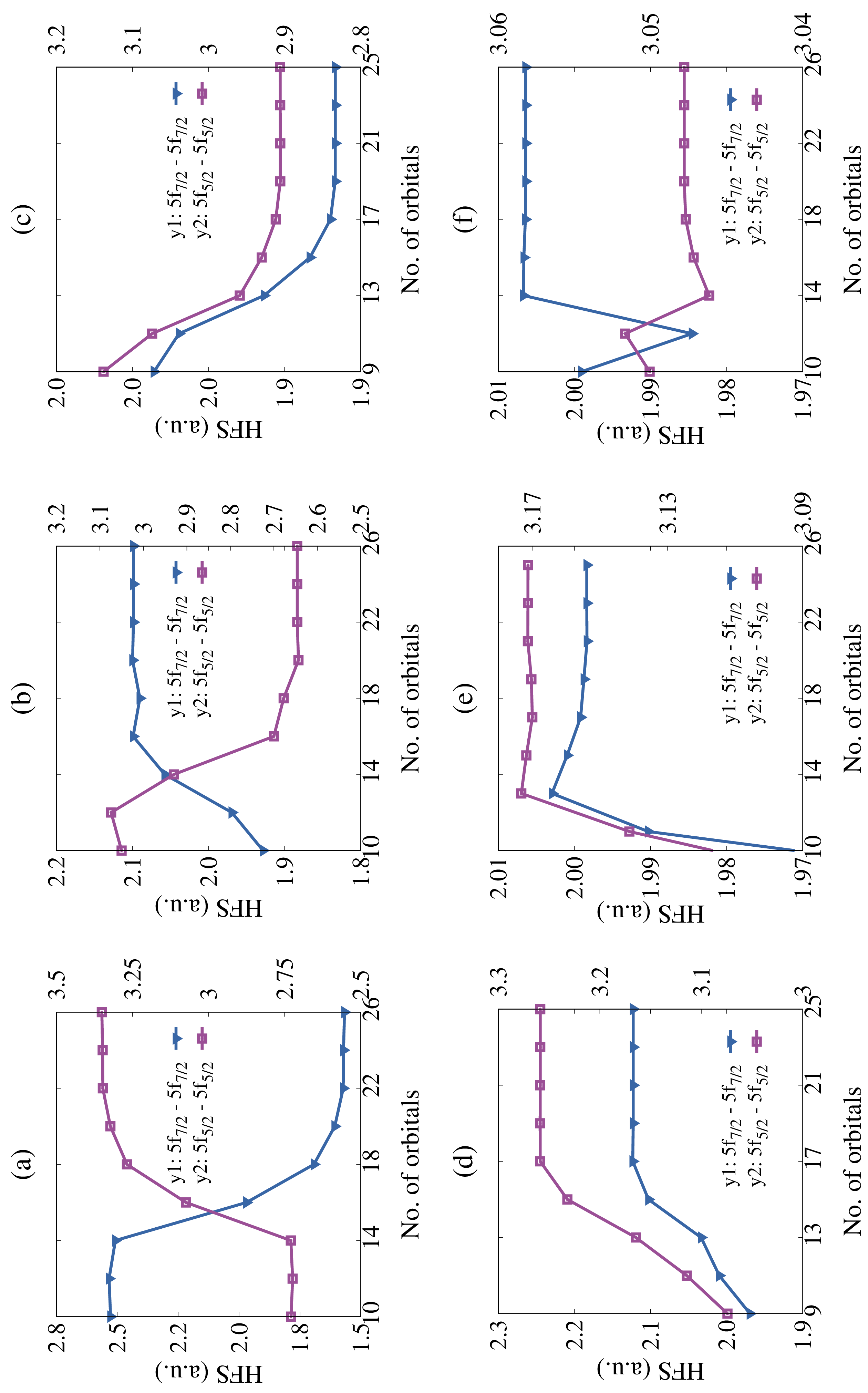}
\caption{Panels ($a$)–($f$) illustrate the basis-set convergence of the magnetic dipole 
hyperfine reduced matrix element of the $5f_{5/2}$ and $5f_{7/2}$ state in $\rm Th^{3+}$. 
The panels correspond to the successive augmentation of orbitals with $s$, $p$, $d$, $f$, 
$g$ and $h$ symmetries, respectively.}
\label{conv_hfs}
\end{figure*}
%%%%%%%%%%%%%%%%%%%%%%%%%%%%%%%%

\section{Scalar polarizabilities}

The static scalar electric-dipole polarizability of an atomic state $v$ is calculated 
using the sum over states (SOS) expression
\begin{equation}
\alpha_0(v) = \frac{2}{3(2J_v+1)} \sum_n \frac{\left|\langle n||D||v\rangle\right|^2}
{E_n-E_v},
\label{alpha_sos}
\end{equation}
where $J_v$ is the total electronic angular momentum of the state $v$, $D$ is the electric-
dipole operator, and $E_n-E_v$ denotes the excitation energy of the intermediate state $n$ 
relative to $v$. The dominant intermediate-state contributions to the scalar \
polarizabilities of the $6d_{3/2}$, $6d_{5/2}$, $5f_{5/2}$, and $5f_{7/2}$ states are 
summarized in Table~\ref{table-static-pol}, along with the corresponding reduced E1 matrix 
elements and individual contributions to the polarizabilities. These data provide the 
detailed numerical contributions underlying the polarizabilities reported in the main text.

%%%%%%%%%%%%%%%%%%%%%%%%%%%%%%%%%%%
%%%%%% Table: Polarizability
%%%%%%%%%%%%%%%%%%%%%%%%%%%%%%%%%%%
\begin{table*}
\begin{center}
\caption{Electric dipole polarizabilities (a.u.) of the $6d_{3/2}$, $6d_{5/2}$, 
$5f_{5/2}$, and $5f_{7/2}$ states calculated using the sum over states approach. The 
dominant E1 matrix elements and their corresponding contributions to the polarizabilities 
are also listed.}
\begin{ruledtabular}
\label{table-static-pol}
\begin{tabular}{crccrc}
%%%%%%%%%%%%%%%%%%%%%%%%%%%%%%%%%%%%%
  \multicolumn{3}{c}{\rm 5f$_{5/2}$}  & \multicolumn{3}{c}{\rm 5f$_{7/2}$}    \\
  \cline{1-3} \cline{4-6} 
  E1 transition  & E1amp & $\alpha$  &  E1 transition & E1amp & $\alpha$  \\
 \hline
$6d_{3/2} \rightarrow 5f_{5/2}$ & $-1.6949$ & 7.6199 & $6d_{5/2} \rightarrow 5f_{7/2}$ & $-2.1086$ & 8.0032   \\
$7d_{3/2} \rightarrow 5f_{5/2}$ & $-0.2051$ & 0.0086 & $7d_{5/2} \rightarrow 5f_{7/2}$ & $-0.2354$ & 0.0087   \\
$8d_{3/2} \rightarrow 5f_{5/2}$ & $-0.1447$ & 0.0032 & $8d_{5/2} \rightarrow 5f_{7/2}$ & $0.1779$  & 0.0037   \\   
$6d_{5/2} \rightarrow 5f_{5/2}$ & $-0.4371$ & 0.3215 & $5g_{7/2} \rightarrow 5f_{7/2}$ & $0.1654$  & 0.0032   \\  
$7d_{5/2} \rightarrow 5f_{5/2}$ & $-0.0490$ & 0.0005 & $5g_{9/2} \rightarrow 5f_{7/2}$ & $-1.0196$  & 0.1226   \\  
$8d_{5/2} \rightarrow 5f_{5/2}$ &  0.0355   & 0.0002 &  &   &    \\  
$5g_{7/2} \rightarrow 5f_{5/2}$ & $-0.8079$ & 0.0999 &  &   &    \\  
\hline
Core               & &  6.8585  &&&  6.8585   \\
CCSD               & & 14.9123  &&& 14.9998    \\
CCSD(T)            & & 15.2351  &&& 15.3135     \\
CCSD(T)+Breit      & & 15.2366  &&& 15.2897      \\
CCSD(T)+Breit+QED  & & 15.2391  &&& 15.2925       \\
Other theory & & 14.33(26)$^{\rm a}$, 13$^{\rm b}$    &&&  14.60$^{\rm c}$   \\
             & & 14.16$^{\rm c}$, 14.67(60)$^{\rm d}$ &&&  14.84(59)$^{\rm d}$   \\
             & & 15.224(33)$^{\rm e}$   &&&     \\
\hline
\multicolumn{3}{c}{\rm 6d$_{3/2}$}  & \multicolumn{3}{c}{\rm 6d$_{5/2}$}    \\
\cline{1-3} \cline{4-6} 
E1 transition  & E1amp & $\alpha$  &  E1 transition & E1amp & $\alpha$  \\
\hline
$7p_{1/2} \rightarrow 6d_{3/2}$ & 2.1755 & 3.3915 & $7p_{3/2} \rightarrow 6d_{5/2}$ & $2.8113$ & 3.2907   \\
$8p_{1/2} \rightarrow 6d_{3/2}$ & 0.2255 & 0.0148 & $8p_{3/2} \rightarrow 6d_{5/2}$ & $0.4671$ & 0.0424   \\
$9p_{1/2} \rightarrow 6d_{3/2}$ & $-0.0774$ & 0.0014 & $9p_{3/2} \rightarrow 6d_{5/2}$ & $0.1877$  & 0.0055   \\     
$7p_{3/2} \rightarrow 6d_{3/2}$ & 0.8618 & 0.4254 & $5f_{5/2} \rightarrow 6d_{5/2}$ & $-0.4372$  & $-0.3216$   \\   
$8p_{3/2} \rightarrow 6d_{3/2}$ & 0.1508 & 0.0064 & $6f_{5/2} \rightarrow 6d_{5/2}$ & $0.6957$  & 0.1046   \\   
$9p_{3/2} \rightarrow 6d_{3/2}$ & 0.0499 & 0.0006 & $7f_{5/2} \rightarrow 6d_{5/2}$ & $-0.2541$  & 0.0105   \\   
$5f_{5/2} \rightarrow 6d_{3/2}$ & 1.6996 & $-11.4937$ & $5f_{7/2} \rightarrow 6d_{5/2}$ & $2.1182$  & $-10.7681$   \\   
$6f_{5/2} \rightarrow 6d_{3/2}$ & $-2.4134$ & 1.8044 & $6f_{7/2} \rightarrow 6d_{5/2}$ & $-3.0758$  & 2.0358   \\   
$7f_{5/2} \rightarrow 6d_{3/2}$ & 0.9301 & 0.2037 & $7f_{7/2} \rightarrow 6d_{5/2}$ & $1.1973$  & 0.2322   \\   
\hline
Core               & & 6.8585  &&& 6.8585   \\
CCSD               & & 1.2130  &&& 1.4906    \\
CCSD(T)            & & 0.7525  &&& 1.1303    \\
CCSD(T)+Breit      & & 0.7518  &&& 1.1297     \\
CCSD(T)+Breit+QED  & & 0.7495  &&& 1.1259   \\
Other theory & & 4.53(81)$^{\rm d}$    &&& 3.67(70)$^{\rm d}$    \\
 \end{tabular}
\end{ruledtabular}
\begin{tabbing}
$^{\rm a}$Ref.\cite{arup-26}-CCSDT,  \\
$^{\rm b}$Ref.\cite{campbell-12} - MBPT (Many-body perturbation theory), \\
$^{\rm c}$Ref.\cite{yu-24} - DFCP (Dirac-Fock plus core polarizability), \\
$^{\rm d}$Ref.\cite{safronova-13a} - LCCSD, \\
$^{\rm e}$Ref.\cite{keele-13} - Expt. \\

\end{tabbing}

\end{center}
\end{table*}

%%%%%%%%%%%%%%%%%%%%%%%%%%%%%%%%%%%%%%%%%%%%%%%%%%%%%%%%%%%%%
% Table: Expectation value of the quadrupole operator Q0   %%
%%%%%%%%%%%%%%%%%%%%%%%%%%%%%%%%%%%%%%%%%%%%%%%%%%%%%%%%%%%%%
\begin{table}
    \caption{Expectation value of the quadrupole operator $Q_{0}$ of $5f_{5/2}$ and $5f_{7/2}$ states with M=0.}
  \label{quad_shift}
  \begin{ruledtabular}
  \begin{tabular}{cccccccc}
      \multicolumn{2}{c}{$5f_{5/2}$}  & \multicolumn{2}{c}{$5f_{7/2}$} \\
      \cline{1-2}  \cline{3-4}
      $F$ & $\langle Q_{0}\rangle$ ($ea_{0}^{2}$)& $F$ & $\langle Q_{0}\rangle$ ($ea_{0}^{2}$) \\
      \hline    
      0  & 0          & 1  &  $-0.3226$      \\
      1  & 0.3869     & 2  &  $-0.1086$       \\
      2  & 0.2443     & 3  &  $-0.1862$        \\
      3  & 0.0279     & 4  &  $-0.3938$         \\
      4  & 0.3455     & 5  &  $-0.7213$          \\
      5  & $-0.9013$  & 6  &  $-1.1733$           \\
        \end{tabular}
        \end{ruledtabular}
\end{table}

%%%%%%%%%%%%%%%%%%%%%%%%%%%%%%%%%%%%%%%%%%%%%%%%%%%%%%%%%%%%%%

\section{Second-order Zeeman shift} 

The presence of an external magnetic field results in a Zeeman shift of the energy 
levels, which can be expanded in terms of linear and quadratic contributions:
\begin{equation}
\Delta E_{M}=C_{M1}B+C_{M2}B^{2},
\end{equation}
where $C_{M1}=\mu_B g_J M$ is the first-order Zeeman coefficient. The linear Zeeman 
shift vanishes for $M=0$. The second-order Zeeman shift arises from the coupling 
between hyperfine-structure levels and can be evaluated using second-order 
perturbation theory \cite{blythe-04}:
\begin{equation}
C_{M2}(F,M) = -(\mu_B g_J)^2 \sum_{F'\neq F} \frac{\left|\langle F'M|J_z| 
FM\rangle\right|^2}{E_{F'}-E_F}.
\end{equation}
For the $J_z$ operator, only the terms satisfying $F'=F\pm1$ contribute to the 
second-order Zeeman coefficient. The corresponding matrix elements are expressed 
in terms of angular-momentum coupling coefficients as \cite{blythe-04}
\begin{equation}
\begin{aligned}
\langle F'M|J_z|FM\rangle = \sqrt{I(I+1)(2I+1)(2F+1)(2F'+1)} \times
\begin{pmatrix}
F & 1 & F' \\
-M & 0 & M
\end{pmatrix}
\begin{Bmatrix}
I & F & J \\
F' & J & 1
\end{Bmatrix}.
\end{aligned}
\end{equation}
The hyperfine energies are calculated as \cite{jonsson_book}
\begin{equation}
E_F^{\rm hfs} = \frac{A}{2}K+\frac{B}{4}N,
\end{equation}
where $A$ and $B$ are the magnetic-dipole and electric-quadrupole hyperfine-structure 
constants, respectively, and
\begin{equation}
K=F(F+1)-I(I+1)-J(J+1),
\end{equation}
\begin{equation}
N= \frac{3K(K+1)-4I(I+1)J(J+1)}{2I(2I-1)J(2J-1)}.
\end{equation}
For $^{229}\mathrm{Th}^{3+}$, with $I=5/2$, the hyperfine-structure constants of the 
$5f_{5/2}$ and $5f_{7/2}$ states are obtained from the calculated $A/\mu_I$ and $B/Q$ 
factors and the extracted nuclear magnetic dipole moment and electric quadrupole moment, 
respectively. The resulting values used in the present calculation are
\begin{equation}
\begin{aligned}
A(5f_{5/2}) &= 77.67~\mathrm{MHz}, &
A(5f_{7/2}) &= 29.98~\mathrm{MHz},\
B(5f_{5/2}) &= 2209.51~\mathrm{MHz}, &
B(5f_{7/2}) &= 2449.52~\mathrm{MHz}.
\end{aligned}
\end{equation}

These hyperfine constants are used to determine the hyperfine-level energies 
$E_F^{\rm hfs}$, which are subsequently employed in the evaluation of the 
second-order Zeeman coefficients. Table \ref{Zeeman_coeff} lists the calculated 
hyperfine-level energies and $C_{M2}$ coefficients for the $M=0$ hyperfine levels 
of the $5f_{5/2}$ and $5f_{7/2}$ states of $^{229}\mathrm{Th}^{3+}$.

%%%%%%%%%%%%%%%%%%%%%%%%%%%%%%%%%%%%%%%%%%%%%%%%%%%%%%
%%%   Table: Second-order Zeeman coefficient   %%%%%%%
%%%%%%%%%%%%%%%%%%%%%%%%%%%%%%%%%%%%%%%%%%%%%%%%%%%%%%
\begin{table}
    \caption{Hyperfine-structure and second-order Zeeman coefficients of 
    $5f_{5/2}$ and $5f_{7/2}$ states with M=0.}
  \label{Zeeman_coeff}
  \begin{ruledtabular}
  \begin{tabular}{cccccccc}
      \multicolumn{3}{c}{$5f_{5/2}$}  & \multicolumn{3}{c}{$5f_{7/2}$} \\
      \cline{1-3}  \cline{4-6}
      $F$ & $\frac{E_F}{h}$ (MHz)  & C$_{M2}$ (Hz/mT$^{2}$) & $F$ & $\frac{E_F}{h}$ (MHz)  & C$_{M2}$ (Hz/mT$^{2}$) \\
      \hline    
      0  & 867.04    &  5824.19     & 1  & 974.97    &  2353.89       \\
      1  & 414.43    &  $-3094.48$  & 2  & 335.07    &  1040.59        \\
      2  & $-291.94$ &   59.84      & 3  & $-362.34$ &  3779.02         \\
      3  & $-854.35$ &  $-9233.75$  & 4  & $-802.31$ &  $-23839.31$      \\
      4  & $-676.24$ &   6078.04    & 5  & $-564.31$ &  1333.65           \\
      5  & 1037.82   &    366.15    & 6  & 874.70    &   332.93            \\
        \end{tabular}
        \end{ruledtabular}
\end{table}

%%%%%%%%%%%%%
\section{Determination of the sensitivity coefficients}
\begin{figure}
\includegraphics[scale = 0.18, angle=-90]{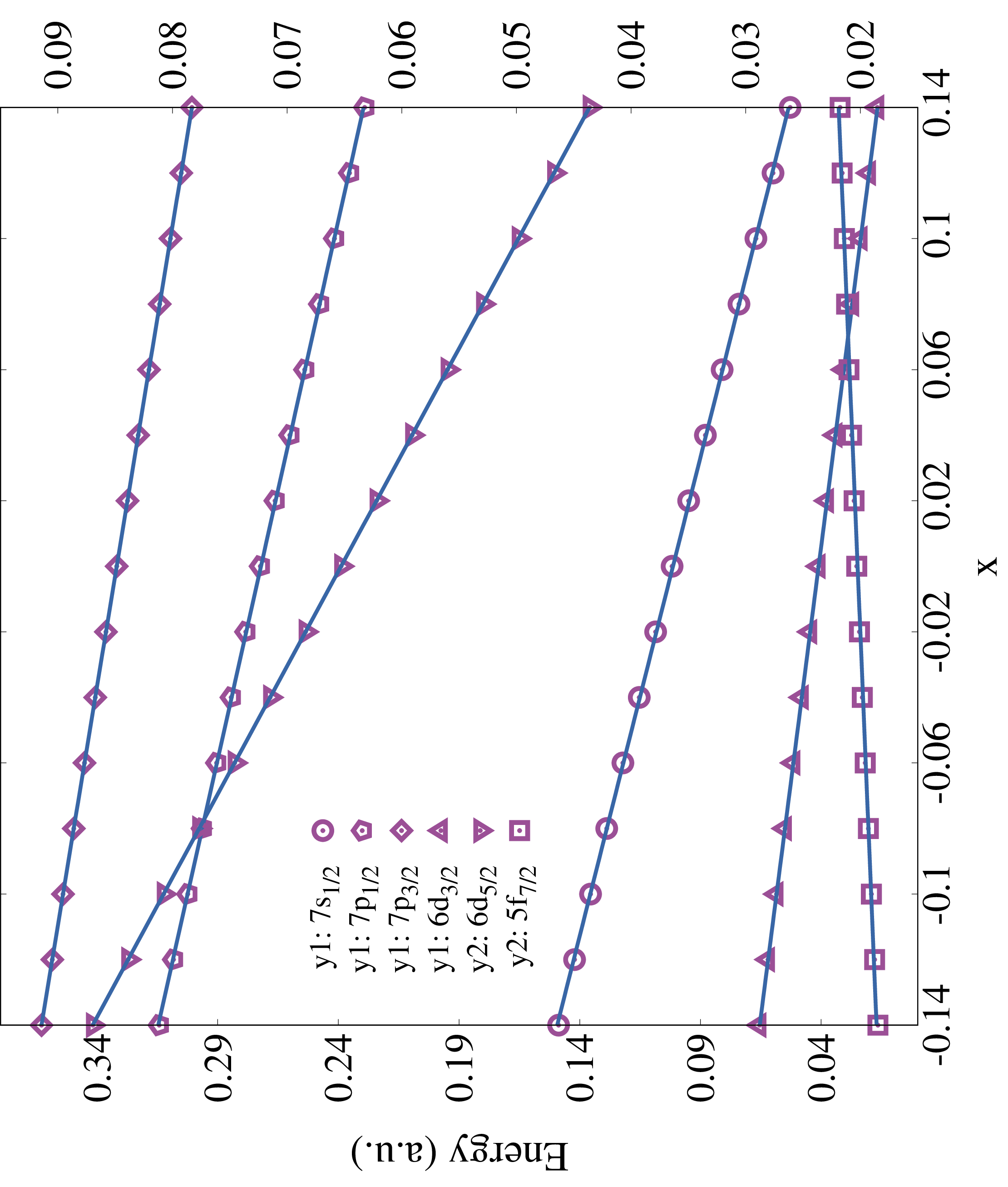}
\caption{Variation of the excitation energies of the low-lying states in $\rm 
Th^{3+}$ as a function of $x=(\alpha/\alpha_0)^2-1$. The solid lines represent 
linear fits to the calculated data points, and the corresponding slopes yield 
the relativistic sensitivity coefficients $q$.}
\label{linear_q}
\end{figure}

The sensitivity coefficients $q$ are determined from the dependence of the transition frequency on
\begin{equation}
x=\left(\frac{\alpha}{\alpha_{\rm lab}}\right)^2-1,
\end{equation}
for which the transition frequency can be expanded around the laboratory value as
\begin{equation}
\omega(x)=\omega_0+qx+\mathcal{O}(x^2).
\end{equation}
To verify the validity of the linear approximation, transition energies were 
calculated for several values of $x$ around $x=0$. The resulting transition 
frequencies are plotted as a function of $x$ in Fig. \ref{linear_q}. The 
calculated points show an essentially linear dependence over the investigated 
range, indicating that the quadratic and higher-order terms are negligible for 
the adopted interval. The sensitivity coefficient $q$ is therefore obtained from 
the slope of a linear fit to the calculated $\omega(x)$ values.

%%%%%%%%%% Figure
%%%%%%%%%%%%%%%

\section{Electron-Bridge Formalism}

The quantities $G_1^{(K)}$, $G_2^{(K)}$, and $G_{12}^{(K)}$ entering the 
electron-bridge enhancement factors are given by \cite{porsev-10, bilous-18}
\begin{equation} 
G_1^{(K)} = \sum_{J_n}\frac{1}{2J_n+1} \left| \sum_{\gamma_k} 
\frac{ \langle \gamma_f J_f \| D \| \gamma_k J_n \rangle \langle 
\gamma_k J_n \| T_K \| \gamma_i J_i \rangle }{ \omega_{ik}+\omega_N }
\right|^2 , 
\end{equation} 

\begin{equation} 
G_2^{(K)} = \sum_{J_n}\frac{1}{2J_n+1} \left| \sum_{\gamma_k} 
\frac{ \langle \gamma_f J_f \| T_K \| \gamma_k J_n \rangle \langle 
\gamma_k J_n \| D \| \gamma_i J_i \rangle }{ \omega_{fk}-\omega_N } 
\right|^2 , 
\end{equation} 
and 
\begin{align} 
G_{12}^{(K)} ={}& 2\sum_{J_tJ_n}(-1)^{J_t+J_n} 
\begin{Bmatrix} 
J_i & J_t & 1\\ 
J_f & J_n & K 
\end{Bmatrix} \nonumber\\ 
&\times \left[ \sum_{\gamma_k} \frac{ \langle \gamma_f J_f \| D \| 
\gamma_k J_n \rangle \langle \gamma_k J_n \| T_K \| \gamma_i J_i \rangle }
{ \omega_{ik}+\omega_N } \right] \nonumber\\ &\times \left[ \sum_{\gamma_s}
\frac{ \langle \gamma_f J_f \| T_K \| \gamma_s J_t \rangle \langle \gamma_s J_t \|
D \| \gamma_i J_i \rangle }{ \omega_{fs}-\omega_N } \right]. 
\end{align} 
Here, $D$ is the electronic electric-dipole operator and $T_K$ denotes the nuclear-
electronic transition operator, with $T_1=T_{M1}$ and $T_2=T_{E2}$. The electronic 
energies entering the denominators are taken from experiment, while the reduced 
matrix elements are calculated using the coupled-cluster method described in the 
main text. 

\section{Complete Electron-Bridge Results} 

Table \ref{table-eb} gives the complete set of calculated electron-bridge 
enhancement factors for the electronic transition channels considered in 
this work. The results are listed for nuclear transition energies of 7.6 
and 8.3 eV. The ratio 
\begin{equation} 
R= \frac{\beta(8.3\;\mathrm{eV})} {\beta(7.6\;\mathrm{eV})} 
\end{equation} 
is also given.

%%%%%%%%%%%%%%%%%%%%%%%%%%%%%%%%%%%%%%%%%%%%%%%%%%%%%%%%%%%%%%%%%%%%%%%%%%
%%%% Enhancement factors in the electron-bridge process (without same)%%%%
%%%%%%%%%%%%%%%%%%%%%%%%%%%%%%%%%%%%%%%%%%%%%%%%%%%%%%%%%%%%%%%%%%%%%%%%%%

\begin{table*}
    \caption{Enhancement factors $\beta$(M1) and $\beta$(E2) for M1 and E2 
    EB channels between different initial and final electronic states in a 
    monovalent $\rm Th^{3+}$ ion. For comparison, we also present the results 
    from other literature \cite{porsev-10, bilous-18} where available. The 
    nuclear isomeric state energy is assumed to be 7.6 eV to match the 
    value used in Ref. \cite{porsev-10, bilous-18}.
}
  \label{table-eb}
  \begin{ruledtabular}
  \begin{tabular}{cccccccccccc}
      Initial  & Final  &  \multicolumn{2}{c}{Present work (E = 8.3 eV)} &  \multicolumn{2}{c}{Present work (E = 7.6 eV)}  
      &  $\frac{\beta_{M1}(8.3 eV)}{\beta_{M1}(7.6 eV)}$  &  $\frac{\beta_{E2}(8.3 eV)}{\beta_{E2}(7.6 eV)}$ &   
      \multicolumn{2}{c}{Ref. \cite{porsev-10}}   &  \multicolumn{2}{c}{Ref. \cite{bilous-18}}  \\
      \cline{3-4} \cline{5-6} \cline{9-10} \cline{11-12}
      && $\beta(M1)$ & $\beta(E2)$ & $\beta(M1)$ & $\beta(E2)$ & &&$\beta(M1)$ & $\beta(E2)$ & $\beta(M1)$ & $\beta(E2)$  \\
      \hline

      $5f_{5/2}$ & $6d_{3/2}$  & 0.0136  & 7.6$\times$10$^{6}$   &  0.0069   & 1.0 $\times$ 10 $^{8}$ 
                 & 1.9710      & 0.076   &  0.0037    & 2 $\times$ 10 $^{8}$ &         &    \\
                 & $6d_{5/2}$  &  0.0759 & 9.5 $\times$ 10 $^{6}$ & 0.0421    &  4.7$\times$ 10 $^{6}$   
                 & 1.8029 & 2.0213 & 0.051  & 5 $\times$ 10 $^{7}$ &         &      \\
                 & $7s_{1/2}$  & 0.0569   & 4.4$\times$ 10 $^{6}$   & 0.0197    &  5.1$\times$ 10 $^{7}$   
                 & 2.8883 & 0.0863 & 0.032  & 5 $\times$ 10 $^{7}$ &  0.082  &   3.4 $\times$ 10$^{7}$      \\
      $5f_{7/2}$ & $6d_{3/2}$  & 0.0265   &  3.3$\times$ 10 $^{5}$  & 0.0281    &  6.5$\times$ 10 $^{5}$   
      & 0.9431 & 0.5077 &    &       &      &      \\
                 & $6d_{5/2}$  &  0.0092  & 5.4$\times$ 10 $^{8}$    & 0.0073    & 3.9$\times$ 10 $^{7}$  
                 & 1.2603 & 13.8462  &     &       &      &      \\
                 & $7s_{1/2}$  & 13.2979   & 3.2$\times$ 10 $^{7}$   &  1.4376   &  4.2$\times$ 10 $^{6}$  
                 & 9.2501  & 7.6190  &   &       &      &      \\
      $6d_{3/2}$ & $5f_{5/2}$  & 0.0099   &  6.3$\times$ 10 $^{6}$   &  0.0112   &  8.2$\times$ 10 $^{6}$    
      & 0.8839   &  0.7683 &  &       &      &      \\
                 & $5f_{7/2}$  & 0.0619   &  7.2$\times$ 10 $^{6}$   & 0.0757    &  1.1$\times$ 10 $^{7}$  
                 & 0.8177 & 0.6545 &     &       &      &      \\
                 & $7p_{1/2}$  & 0.0004   &  3.2$\times$ 10 $^{5}$   &  0.0001   &  2.7$\times$ 10 $^{5}$ 
                 & 4.000 & 1.1852 &     &       &  0.0022  & 1.2 $\times$ 10$^{7}$  \\
                 & $7p_{3/2}$  &  8.4$\times$ 10 $^{-5}$  &  2.4$\times$ 10 $^{5}$  &  -5.76$\times$ 10 $^{-5}$  
                 &  -3.0$\times$ 10 $^{5}$     & $-1.4583$ & $-0.8000$ &     &       &      &      \\
      $6d_{5/2}$ & $5f_{5/2}$  &  0.0438  & 1.2 $\times$ 10$^{7}$   & 0.0529    & 1.6 $\times$ 10$^{7}$      
      & 0.8279 & 0.7500 &   &       &      &      \\
                 & $5f_{7/2}$  & 0.0037   & 4.3 $\times$ 10$^{6}$     & 0.0039    & 5.2 $\times$ 10$^{6}$ 
                 &  0.9487 & 0.8269 &   &       &      &      \\
                 & $7p_{1/2}$  &  0.0065  & 1.9 $\times$ 10$^{7}$   & 0.0034    &  1.6 $\times$ 10$^{7}$  
                 & 1.9118 & 1.1875 &     &       &  0.013   &  3.6 $\times$ 10$^{7}$  \\
                 & $7p_{3/2}$  &   1.47 $\times$ 10$^{-4}$  & 1.6 $\times$ 10$^{6}$   & 5.28 $\times$ 10$^{-6}$    
                 &  4.5 $\times$ 10$^{4}$   & 27.8409 & 35.5556 &    &       &  2.4 $\times$ 10$^{-5}$  
                 &  2.4 $\times$ 10$^{5}$     \\
      $7p_{1/2}$ & $6d_{3/2}$  & 0.8979  & 1.3 $\times$ 10$^{11}$   &  1.9503   & 6.6 $\times$ 10$^{9}$    
      & 0.4604 & 19.6969 &     &       &      &      \\
                 & $6d_{5/2}$  &  0.7785  & 1.8 $\times$ 10$^{10}$   & 1.0302    &  2.7 $\times$ 10$^{10}$  
                 &  0.7557  &  0.6667  &     &       &      &      \\
                 & $7s_{1/2}$  &  10.3201  & 3.6 $\times$ 10$^{10}$   &  10.6329   & 6.2 $\times$ 10$^{10}$  
                 & 0.9706 & 0.5806  &     &       &      &      \\
      $7p_{3/2}$ & $6d_{3/2}$  &  296.3427  & 2.7 $\times$ 10$^{12}$   &  3.2209   &  1.9 $\times$ 10$^{13}$  
      & 92.0062   & 0.1421  &     &       &      &      \\
                 & $6d_{5/2}$  &  2455.0232  & 2.2 $\times$ 10$^{13}$   & 1.0762    &  1.9 $\times$ 10$^{10}$  
                 &  2281.1961   & 1157.8947 &     &       &      &      \\
                 & $7s_{1/2}$  & 208.1206   & 9.3 $\times$ 10$^{11}$   & 24.5084    &  1.5 $\times$ 10$^{13}$  
                 &  8.4918  & 0.0620   &     &       &      &      \\
      $7s_{1/2}$ & $5f_{5/2}$  & 0.0156   & 4.3 $\times$ 10$^{7}$   & 0.0188    & 6.1 $\times$ 10$^{7}$    
      & 0.8298 &  0.7049   &     &       &      &      \\
                 & $5f_{7/2}$  &    &  2.7 $\times$ 10$^{7}$  &     & 3.8 $\times$ 10$^{7}$     & & 0.7105 
                 &    &       &      &      \\
                 & $7p_{1/2}$  &  6.7912  & 4.7 $\times$ 10$^{8}$   &  3.4631   &  4.6 $\times$ 10$^{8}$  
                 & 1.9610 & 1.0217 & 19  &  7 $\times$ 10$^{8}$  & 23   &  6.6 $\times$ 10$^{8}$    \\
                 & $7p_{3/2}$  &  4.1786  & 1.8 $\times$ 10$^{8}$   &  1.1679   & 1.1 $\times$ 10$^{8}$   
                 & 3.5779 & 1.6364 & 4.4 &  1 $\times$ 10$^{8}$     & 5.2  &  9.3 $\times$ 10$^{7}$    \\
      
        \end{tabular}
        \end{ruledtabular}
        \begin{tabbing}

$^{\rm a}$Ref.\cite{porsev-10}- DHF + RPA + $\Sigma$ (Dirac Hartree-Fock + 
Random phase approximation + Self-energy correction), \\
$^{\rm b}$Ref.\cite{bilous-18}-DHF + RPA. \\

\end{tabbing}
\end{table*}
%%%%%%%%%%%%%%%%%%%%%%%%%

%%%%%%%%%%%%%%%%%%%%%%%%%%%%%%%%%%%%%%%%%%%%%%%%%%%%%%%%%%%%%
%%%   Table: Second-order Zeeman coefficient  (Cf17+) %%%%%%%
%%%%%%%%%%%%%%%%%%%%%%%%%%%%%%%%%%%%%%%%%%%%%%%%%%%%%%%%%%%%%
\begin{table}
    \caption{Hyperfine-structure and second-order Zeeman coefficients (C$_{M2}$) of 
    $6p_{1/2}$ and $5f_{5/2}$ states with $M=0$ in $\rm ^{251}Cf^{17+}$.
    The values of $\frac{E_F}{h}$ and C$_{M2}$ are given in terms of MHz times $g_{I}$ and 
    kHz/(mT$^{2}$ $\times 1/g_I)$}
  \label{Zeeman_coeff}
  \begin{ruledtabular}
  \begin{tabular}{crrcrrcrr}
      \multicolumn{3}{c}{$6p_{1/2}$} & \multicolumn{3}{c}{$5f_{5/2}$}  \\
      \cline{1-3}  \cline{4-6} \cline{7-9}
      $F$ & $\frac{E_F}{h}$  & C$_{M2}$  & $F$ & $\frac{E_F}{h}$  & C$_{M2}$ \\
      \hline    
      0  & $-149667.75$ & $-0.109$ & 2  & $-3080$ & $-6.811$  \\
      1  &  49889.25    &   0.109  & 3  &  2200   &   6.811    \\
        \end{tabular}
        \end{ruledtabular}
\end{table}

%%%%%%%%%%%%%

%%%%%%%%%%%%%%%%%%%%%%%%%%%%%%%%%%%%%%%%%%%%%%%%%%%%%%%%%%%%%
%%%   Table: Second-order Zeeman coefficient  (Cm15+) %%%%%%%
%%%%%%%%%%%%%%%%%%%%%%%%%%%%%%%%%%%%%%%%%%%%%%%%%%%%%%%%%%%%%
\begin{table}
    \caption{Hyperfine-structure and second-order Zeeman coefficients (C$_{M2}$) of 
    $6p_{1/2}$, $5f_{5/2}$ and $5f_{7/2}$ states with $M=0$ in $\rm ^{247}Cm^{15+}$.
    The values of $\frac{E_F}{h}$ and C$_{M2}$ are given in terms of MHz times $g_{I}$ and 
    kHz/(mT$^{2}$ $\times 1/g_I)$}
  \label{Zeeman_coeff}
  \begin{ruledtabular}
  \begin{tabular}{crrcrrcrr}
      \multicolumn{3}{c}{$6p_{1/2}$} & \multicolumn{3}{c}{$5f_{5/2}$}  & \multicolumn{3}{c}{$5f_{7/2}$} \\
      \cline{1-3}  \cline{4-6} \cline{7-9}
      $F$ & $\frac{E_F}{h}$  & C$_{M2}$  & $F$ & $\frac{E_F}{h}$  & C$_{M2}$  & $F$ & $\frac{E_F}{h}$   & C$_{M2}$   \\
      \hline    
      4  & $-435363.5$ & $-0.275$ & 2  & $-19263.75$ & $-67.262$ & 1 & $-19500.25$ & $-486.216$ \\
      5  &  356206.5   &   0.275  & 3  & $-15060.75$ &    8.561  & 2 & $-17474.25$ &   139.820  \\
         &             &          & 4  &  $-9456.75$ &   16.209  & 3 & $-14435.25$ &   102.085  \\
         &             &          & 5  &  $-2451.75$ &   15.672  & 4 & $-10383.25$ &    72.863  \\
         &             &          & 6  &    5954.25  &   14.119  & 5 & $-5318.25$  &    55.534  \\
         &             &          & 7  &   15761.25  &   12.699  & 6 &    759.75   &    44.858  \\
         &             &          &    &             &           & 7 &   7850.75   &    37.904  \\
         &             &          &    &             &           & 8 &  15954.75   &    33.151  \\
      
        \end{tabular}
        \end{ruledtabular}
\end{table}

%%%%%%%%%%%%%

%%%%%%%%%%%%%%%%%%%%%%%%%%%%%%%%%%%%%%%%%%%%%%%%%%%%%%%%%%%%%
%%%   Table: Second-order Zeeman coefficient  (Bk16+) %%%%%%%
%%%%%%%%%%%%%%%%%%%%%%%%%%%%%%%%%%%%%%%%%%%%%%%%%%%%%%%%%%%%%
\begin{table}
    \caption{Hyperfine-structure and second-order Zeeman coefficients (C$_{M2}$) of 
    $6p_{1/2}$, $5f_{5/2}$ and $5f_{7/2}$ states with $M=0$ in $\rm ^{249}Bk^{16+}$.
    The values of $\frac{E_F}{h}$ and C$_{M2}$ are given in terms of MHz times $g_{I}$ and 
    kHz/(mT$^{2}$ $\times 1/g_I)$}
  \label{Zeeman_coeff}
  \begin{ruledtabular}
  \begin{tabular}{crrcrrcrr}
      \multicolumn{3}{c}{$6p_{1/2}$} & \multicolumn{3}{c}{$5f_{5/2}$}  & \multicolumn{3}{c}{$5f_{7/2}$} \\
      \cline{1-3}  \cline{4-6} \cline{7-9}
      $F$ & $\frac{E_F}{h}$  & C$_{M2}$  & $F$ & $\frac{E_F}{h}$  & C$_{M2}$  & $F$ & $\frac{E_F}{h}$   & C$_{M2}$   \\
      \hline    
      3  & $-404005.5$ & $-0.030$ & 1  & $-17730$ & $-102.736$ & 0 & $-17640$ & $-1199.359$ \\
      4  &  314226.5   &   0.030  & 2  & $-14578$ &    33.158  & 1 & $-16520$ &    742.462  \\
         &             &          & 3  &  $-9850$ &    24.733  & 2 & $-14280$ &    187.653  \\
         &             &          & 4  &  $-3546$ &    18.279  & 3 & $-10920$ &     95.188  \\
         &             &          & 5  &    4334  &    14.459  & 4 & $-6440$  &     61.563  \\
         &             &          & 6  &   13790  &    12.107  & 5 & $-840$   &     45.396  \\
         &             &          &    &          &            & 6 &   5880   &     36.437  \\
         &             &          &    &          &            & 7 &  13720   &     30.753  \\
      
        \end{tabular}
        \end{ruledtabular}
\end{table}

%%%%%%%%%%%%%

%%%%%%%%%%%%%%%%%%%%%%%%%%%%%%%%%%%%%%%%%%%%%%%%%%%%%%%%%%%%%%%%%%%%%%%%%%%%%%%
%%%%%%%%%%%                References                    %%%%%%%%%%%%%%%%%%%%%%
%%%%%%%%%%%%%%%%%%%%%%%%%%%%%%%%%%%%%%%%%%%%%%%%%%%%%%%%%%%%%%%%%%%%%%%%%%%%%%%

\bibliography{th3+}